\documentclass{article}
\usepackage{iclr2027_conference,times}
\usepackage[T1]{fontenc}
\usepackage{amsmath,amssymb,booktabs,array,graphicx}
\usepackage{hyperref,url,multirow}
\usepackage{enumitem}
\usepackage{titletoc}
\usepackage[titletoc]{appendix}
\usepackage{tikz}
\usetikzlibrary{arrows.meta,positioning,calc}
\usepackage{pgfplots}
\pgfplotsset{compat=1.18}
\usepgfplotslibrary{groupplots}

\usepackage{twemojis}

\hypersetup{
    colorlinks=true,
    citecolor=orange,
    linkcolor=teal,
    urlcolor=teal,
}

\usepackage[capitalise,noabbrev]{cleveref}

\newcommand{\R}{\mathbb{R}}
\newcommand{\C}{\mathbb{C}}
\newcommand{\sq}{\mathrm{SQ}}
\newcommand{\train}{\mathcal{D}_{\mathrm{tr}}}
\newcommand{\test}{\mathcal{D}_{\mathrm{te}}}
\newcommand{\items}{\mathcal{I}}

\usepackage{xspace}
\newcommand{\method}{CiRe\xspace}
\DeclareMathOperator{\Real}{Re}

\newcommand{\affmarkemoji}[1]{\raisebox{0.50ex}{\twemoji[height=1.45ex]{#1}}}

\newcommand{\affinlineemoji}[1]{\raisebox{-0.25ex}{\twemoji[height=1.9ex]{#1}}\,}

\newcommand{\instpoliba}{\affmarkemoji{oyster}}
\newcommand{\instsapienza}{\affmarkemoji{bank}}
\newcommand{\instedinburgh}{\affmarkemoji{unicorn}}
\newcommand{\instklagenfurt}{\affmarkemoji{dragon}}
\newcommand{\instminimlai}{\affmarkemoji{castle}}

\title{What If Recommender Systems Were Circuits?\\}

\author{\parbox{\dimexpr\textwidth-2\tabcolsep\relax}{\centering
  \textbf{Matteo Attimonelli\instpoliba\instsapienza \quad
  Claudio Pomo\instpoliba \quad
  Tommaso Di Noia\instpoliba}\\
  \textbf{Dietmar Jannach\instklagenfurt \quad
  Antonio Vergari\instedinburgh \quad
  Pasquale Minervini\instedinburgh\instminimlai}\\[0.7em]
  \affinlineemoji{oyster}Politecnico di Bari \quad
  \affinlineemoji{bank}Sapienza University of Rome \quad
  \affinlineemoji{unicorn}University of Edinburgh\\
  \affinlineemoji{dragon}University of Klagenfurt \quad
  \affinlineemoji{castle}Miniml.AI\\[0.7em]
  {\normalfont\ttfamily matteo.attimonelli@poliba.it}
}}

\iclrfinalcopy

\begin{document}
\maketitle

\fancyhead{}
\lhead{\textit{Preprint}}

\begin{abstract}

Recommender system research largely focused on learning richer user and item representations and designing novel objective functions, while many approaches still model user-item interactions as a simple factorization realized via a dot product.
We revisit this factorised component from a probabilistic perspective, asking whether it can support tractable probabilistic inference and learning, without redesigning the underlying recommender architecture.
To this end, we introduce \emph{\method}, a plug-in interaction head that replaces the usual dot product with a nonnegative squared circuit, thus delivering a tractable generative model that can be trained with maximum likelihood, avoiding the use of negative sampling and supporting probabilistic queries over user--item interactions.
We show that across nine recommender architectures and five datasets, \method{} frequently matches or improves top-$k$ ranking performance with the strongest results combining circuit parametrisation and likelihood training.
For simple encoders, removing negative sampling can also reduce training time, whereas richer architectures exhibit different computational trade-offs, which we analyse.
Our code is available at \href{https://anonymous.4open.science/r/CiRe-2B56/}{\underline{https://anonymous.4open.science/r/CiRe-2B56/}}.

\end{abstract}

\section{Introduction}
\label{sec:introduction}

Recommender systems (RSs) aim to identify the items that are most relevant to a user from observed interactions~\citep{DBLP:books/daglib/0033056}. A large class of recommenders inherits the basic structure of matrix factorisation: users and items are mapped to latent representations and combined through a simple factorised interaction, typically a dot product~\citep{DBLP:journals/computer/KorenBV09}. Recent work has focused on improving how these representations are constructed, through graph propagation~\citep{DBLP:conf/sigir/0001DWLZ020}, self-supervision~\citep{DBLP:conf/sigir/WuWF0CLX21}, and multimodal information~\citep{DBLP:journals/eswa/AttimonelliDFMPN26}, or on developing richer learning objectives to improve recommendation accuracy~\citep{DBLP:conf/www/ZhouZLZMWYJ23,DBLP:conf/mm/ZhouS23}, often introducing additional training components and computational cost. Many factorisation-based recommenders are trained with Bayesian Personalized Ranking (BPR)~\citep{DBLP:conf/uai/RendleFGS09}, sometimes alongside auxiliary objectives. Such objectives rely on negative sampling to construct pairwise preference comparisons, introducing additional training overhead and making the learning signal dependent on the sampling strategy~\citep{DBLP:conf/wsdm/RendleF14}.
Yet, many of these models still combine their final user and item representations through the same factorised interaction~\citep{DBLP:journals/tors/MalitestaCPMNS25}.

In this work, we revisit this shared factorised interaction from a probabilistic perspective. Recent results connecting tensor factorisations and \emph{probabilistic circuits} (PCs) \citep{darwiche2003differential,vergari2019tractable,choi2020pc} provide the theoretical basis for this direction.
PCs are structured computational graphs composed of sums and products that, under suitable structural conditions, support tractable operations such as exact normalisation and marginalisation~\citep{DBLP:conf/nips/VergariCLTB21}. Low-rank tensor factorisations admit equivalent sum--product circuit representations, placing matrix factorisation---the interaction underlying many recommenders---within this computational framework~\citep{DBLP:journals/tmlr/LoconteMGPCQVV25}. Previous work has further shown that factorised predictors can be transformed into nonnegative, tractably normalisable probability models through squared circuit constructions~\citep{DBLP:conf/nips/LoconteMPV23}.
Overall, these results suggest a principled route for turning the factorised interaction of existing recommenders into a tractable probabilistic model, enabling probabilistic queries over user--item interactions, likelihood-based evaluation, and the assessment of properties such as calibration~\citep{DBLP:conf/icml/GuoPSW17,DBLP:conf/aaai/KweonKY22}.
We therefore ask whether this probabilistic reformulation can retain the ranking effectiveness of the original recommender while enabling maximum likelihood training without sampled negative items in the objective.

\begin{figure}[t]
\centering
\setlength{\abovecaptionskip}{0pt}
\resizebox{\textwidth}{!}{%
\begin{tikzpicture}

\begin{groupplot}[
  group style={
    group size=3 by 1,
    horizontal sep=1.05cm
  },
  width=6.6cm,
  height=5.4cm,
  ymin=0,
  ymajorgrids,
  grid style={black!12},
  xtick=data,
  tick label style={font=\scriptsize},
  label style={font=\small},
  title style={font=\small},
  x tick label style={
    rotate=25,
    anchor=east
  },
  enlarge x limits=0.15,
  scaled y ticks=false,
  yticklabel style={
    /pgf/number format/fixed
  },
]

\nextgroupplot[
  ybar=1.2pt,
  bar width=6.5pt,
  symbolic x coords={BPRMF,LightGCN,NGCF,VBPR},
  title={Clothing},
  ylabel={Recall@20},
  ymax=0.11,
  ytick={0,0.05,0.10},
  yticklabels={0,0.05,0.10},
]
\addplot[fill=orange!90!black, draw=orange!90!black] coordinates {
  (BPRMF,0.0620) (LightGCN,0.0629) (NGCF,0.0543) (VBPR,0.0705)};
\addplot[fill=teal, draw=teal] coordinates {
  (BPRMF,0.0649) (LightGCN,0.0678) (NGCF,0.0593) (VBPR,0.0998)};
\addplot[fill=purple!85!black, draw=purple!85!black] coordinates {
  (BPRMF,0.0682) (LightGCN,0.0691) (NGCF,0.0675) (VBPR,0.1015)};

\nextgroupplot[
  ybar=1.2pt,
  bar width=6.5pt,
  symbolic x coords={BPRMF,LightGCN,NGCF,VBPR},
  title={Sports},
  ymax=0.13,
  ytick={0,0.05,0.10},
  yticklabels={0,0.05,0.10},
]
\addplot[fill=orange!90!black, draw=orange!90!black] coordinates {
  (BPRMF,0.1004) (LightGCN,0.0943) (NGCF,0.0924) (VBPR,0.1066)};
\addplot[fill=teal, draw=teal] coordinates {
  (BPRMF,0.0934) (LightGCN,0.1076) (NGCF,0.0911) (VBPR,0.1168)};
\addplot[fill=purple!85!black, draw=purple!85!black] coordinates {
  (BPRMF,0.0995) (LightGCN,0.1078) (NGCF,0.0994) (VBPR,0.1161)};

\nextgroupplot[
  ybar=1.2pt,
  bar width=6.5pt,
  symbolic x coords={BPRMF,LightGCN,NGCF,VBPR},
  title={Baby},
  ymax=0.115,
  ytick={0,0.05,0.10},
  yticklabels={0,0.05,0.10},
]
\addplot[fill=orange!90!black, draw=orange!90!black] coordinates {
  (BPRMF,0.0856) (LightGCN,0.0980) (NGCF,0.0754) (VBPR,0.0944)};
\addplot[fill=teal, draw=teal] coordinates {
  (BPRMF,0.0740) (LightGCN,0.0967) (NGCF,0.0781) (VBPR,0.0972)};
\addplot[fill=purple!85!black, draw=purple!85!black] coordinates {
  (BPRMF,0.0865) (LightGCN,0.0956) (NGCF,0.0810) (VBPR,0.0975)};

\end{groupplot}

\node[
  anchor=north,
  yshift=-0.65cm,
  font=\small
]
at ($(group c1r1.south)!0.5!(group c3r1.south)$)
{
  \textcolor{orange!90!black}{\rule{8pt}{8pt}}
  ~Original encoder
  \qquad
  \textcolor{teal}{\rule{8pt}{8pt}}
  ~SQ
  \qquad
  \textcolor{purple!85!black}{\rule{8pt}{8pt}}
  ~$\mu$SQ
};

\end{tikzpicture}%
}
\caption{Recall@20 of four recommenders using the original models, the squared circuit (SQ), and the monotone-squared circuit ($\mu$SQ), on three of the five datasets; \cref{tab:joint-anchor} reports all five. Both circuits are trained by joint maximum likelihood.}
\label{fig:intro-recall}
\end{figure}
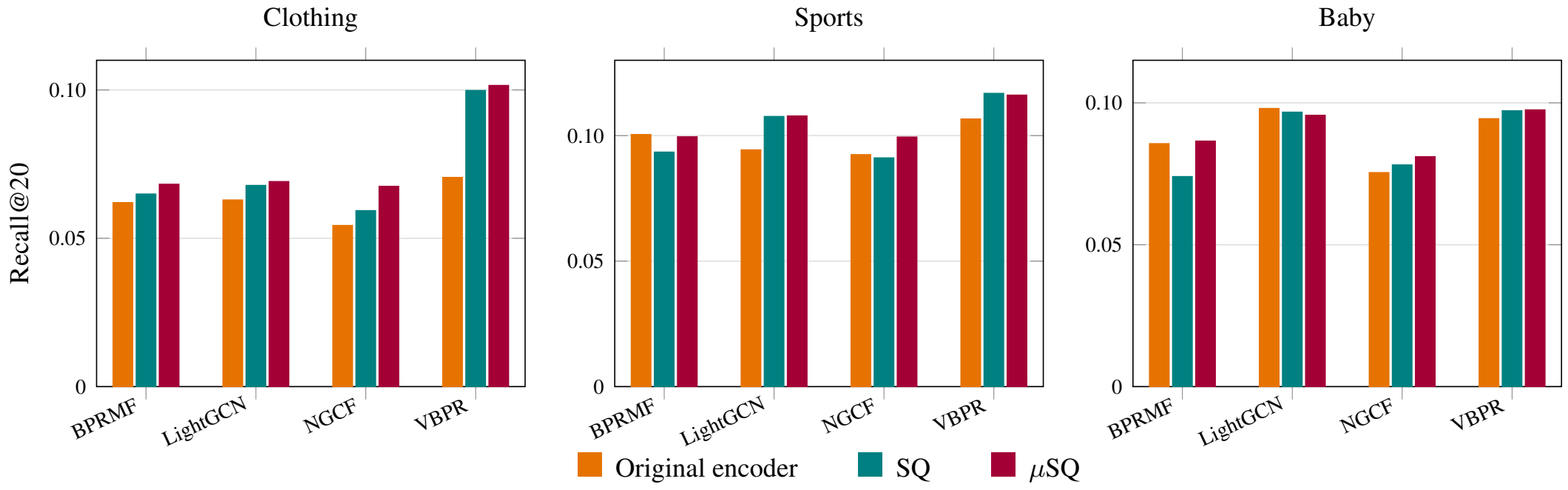

Building on this, we introduce \emph{\method{}}, a framework for \emph{circuitising} (i.e., converting to PCs) existing factorisation-based recommenders: we retain the encoder's representation-learning design, replace only its final factorised interaction with a tractable probabilistic circuit, and train the resulting model end-to-end. We consider squared and monotone-squared circuit constructions, which turn the original interaction into a nonnegative user--item mass while preserving tractable normalisation. For both families, the required normalisers reduce to compact Gram-matrix contractions of the learned representations. The circuitised recommender therefore defines a tractable joint distribution over user--item interactions and can be trained by maximum likelihood without negative sampling in the principal recommendation objective.

Across nine recommender architectures and five datasets, \method{} frequently matches or improves the top-$k$ ranking performance of the original models (see~\cref{fig:intro-recall}).
Our experiments identify the circuitisation recipe as the most consistent contributor to these gains, while neither circuit parametrisation nor likelihood training alone consistently achieves the strongest results.
Furthermore, recognising that recommendation is a discriminative task, we also train \method{} by conditional maximum likelihood; its ranking performance is broadly in line with joint training, with no systematic advantage for either formulation. We further evaluate more structured circuit variants, but find that additional circuit complexity improves held-out likelihood more consistently than ranking.
Overall, a simple probabilistic reparametrisation of the final interaction, combined with maximum-likelihood training, equips existing recommenders with normalised probabilities and probabilistic queries while retaining or improving their ranking performance. For simple encoders, removing negative sampling from recommendation objectives can additionally reduce training cost.

Our main contributions are:
\textbf{C1)} We introduce \emph{\method{}}, a framework for converting the final factorised interaction of existing recommenders into a tractable probabilistic model while retaining their representation-learning design.
\textbf{C2)} Building on established factorisation--circuit constructions, we adapt squared probabilistic circuits to recommendation and derive compact Gram-matrix forms for their joint and user-conditional normalisers, enabling maximum-likelihood training without negative sampling in the principal recommendation objective.
\textbf{C3)} Across nine recommender architectures and five datasets, we show that \method{} frequently preserves or improves top-$k$ ranking, identify circuitisation recipe as a consistent contributor to these gains, and characterise how joint versus conditional training, circuit structure, and encoder complexity affect accuracy, likelihood and computational cost.

\section{Circuitising factorisation-based recommenders}
\label{sec:method}

\begin{figure}[t]
    \centering
    \includegraphics[width=1\linewidth]{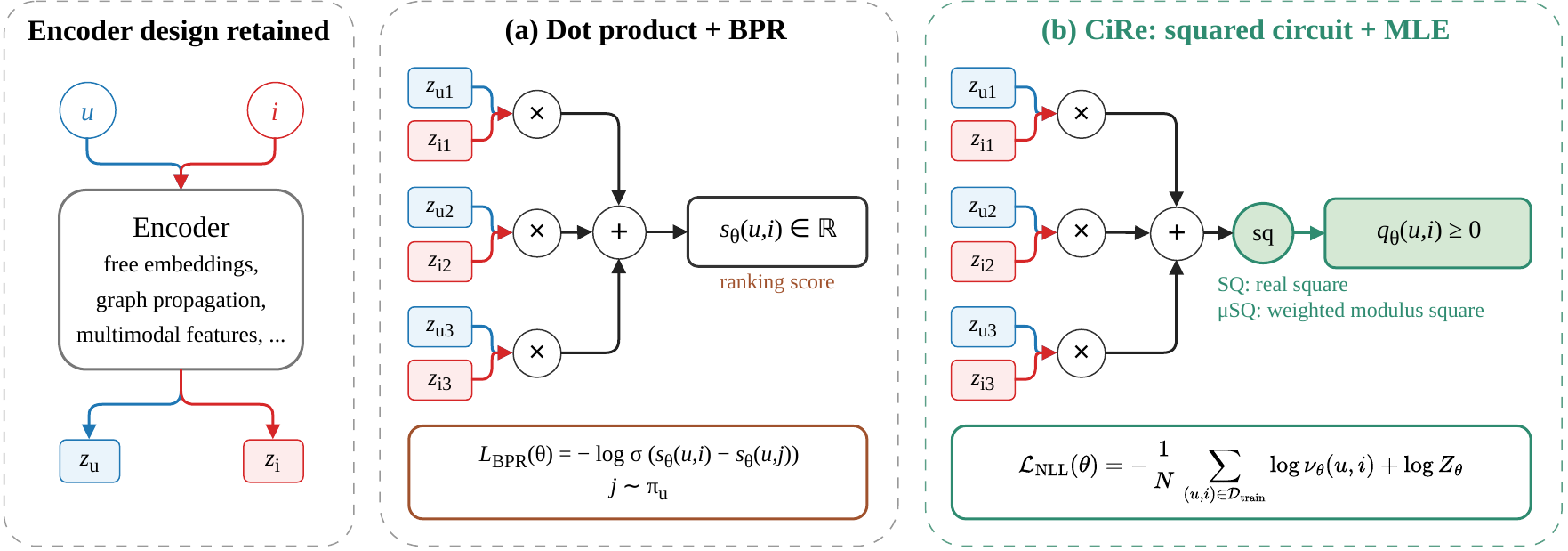}
    \caption{Overview of \emph{\method{}}. The encoder is retained, while the factorised score is replaced by an SQ or $\mu$SQ circuit interaction with exact Gram-based normalisation. The model is trained by maximum likelihood without negative sampling in the principal objective.}
\label{fig:overview}
\end{figure}

We introduce \emph{\method{}}, a recipe for converting factorisation-based recommenders into tractable probabilistic models, illustrated in~\cref{fig:overview}. \method{} retains the encoder's representation-learning design and replaces its final factorised interaction with a nonnegative circuit whose normaliser can be evaluated exactly. The encoder and circuit parameters are trained jointly by maximum likelihood.

\paragraph{Factorisation-based recommendation}
Let $\mathcal U$ and $\items$ denote sets of $U$ users and $I$ items, and let
$\train\subseteq\mathcal U\times\items$ contain the observed interactions.
We consider recommenders whose encoder produces user and item representations
$e_u,e_i\in\R^d$, combined through
\begin{equation}
s_\theta(u,i)
=
e_u^\top e_i
=
\sum\nolimits_{r=1}^{d}e_{ur}e_{ir}.
\label{eq:dot}
\end{equation}
In classical matrix factorisation these representations are learned directly as embeddings~\citep{DBLP:journals/computer/KorenBV09}, whereas graph- and content-based recommenders derive them through interaction propagation or side information~\citep{DBLP:conf/sigir/0001DWLZ020,DBLP:conf/aaai/HeM16}. Despite these different representation-learning mechanisms, their final interaction can retain the same factorised form.

A common training objective is Bayesian Personalized Ranking (BPR)~\citep{DBLP:conf/uai/RendleFGS09}. Given $(u,i)\sim\operatorname{Unif}(\train)$ and an alternative item $j\sim\pi_u$, BPR minimises
\begin{equation}
\mathcal L_{\mathrm{BPR}}(\theta)
=
-\mathbb E_{(u,i),j}
\log\sigma\!\left(s_\theta(u,i)-s_\theta(u,j)\right),
\label{eq:bpr}
\end{equation}
where $\sigma$ denotes the logistic function. BPR maximises the likelihood of pairwise preference relations constructed from sampled alternatives, instead of the likelihood of a distribution over user--item interactions. Regularisation and model-specific auxiliary losses may be added to this objective.

\paragraph{Circuitising the factorised interaction}
\label{sec:circuits}
\label{sec:heads}

A \emph{circuit} is a directed acyclic computational graph composed of input, sum, and product units~\citep{DBLP:conf/nips/VergariCLTB21}. Each unit has a \emph{scope}, the set of variables on which its output depends. A circuit is \emph{smooth} when the inputs to each sum unit have the same scope and \emph{decomposable} when the inputs to each product unit have disjoint scopes. With tractably summable input functions, these properties allow sums over variables to be computed efficiently.
A \emph{probabilistic circuit} (PC) is a circuit whose output is a nonnegative function $q(\mathbf x)$. If its total mass is finite and positive, it defines
\(
p(\mathbf x)
=q(\mathbf x)/Z
\), with
\(
Z=\sum_{\mathbf x}q(\mathbf x).
\label{eq:pc_probability}
\)

Different circuit families enforce nonnegativity in different ways.
These constructions connect naturally to factorised models. Matrix and tensor factorisations admit equivalent sum--product circuit representations because their entries are computed through sums and products of lower-dimensional factors~\citep{DBLP:journals/tmlr/LoconteMGPCQVV25}. In particular, the recommender interaction in \cref{eq:dot} is a shallow smooth and decomposable circuit: each term combines a user-specific and an item-specific factor, while the outer sum aggregates the latent dimensions. With unrestricted embeddings, however, its output may be negative and therefore cannot directly represent probability mass.

Building on this connection, \method{} replaces the final factorised interaction with one of two circuit families: a squared interaction (SQ) and a monotone sum-of-compatible-squares interaction ($\mu\mathrm{SOCS}$). We instantiate both through complex-valued adapters applied to the encoder outputs, producing $z_u,z_i\in\C^d$. Complex parametrisations are convenient for these constructions as the modulus square of a complex circuit is real and nonnegative, with
$|c(\mathbf x)|^2=(\Real c(\mathbf x))^2+(\operatorname{Im}c(\mathbf x))^2$, linking complex squared circuits to sums of compatible real squares~\citep{DBLP:conf/aaai/LoconteMV25}.

The SQ interaction squares the real part of the complex factorised interaction:

\begin{equation}
q_{\sq}(u,i)
=
\left[
\Real\sum\nolimits_{r=1}^{d}z_{ur}\overline{z_{ir}}
\right]^2.
\label{eq:sq}
\end{equation}

For $\mu\mathrm{SOCS}$, we partition the $d$ complex dimensions into $S$ disjoint blocks $\{\mathcal B_s\}_{s=1}^{S}$, with $S$ dividing $d$, and introduce user and item weights $g_u,h_i\in\R^K$:
\begin{equation}
q_{\mu}^{S,K}(u,i)
=
\left[
\sum\nolimits_{k=1}^{K}e^{g_{uk}+h_{ik}}
\right]
\left[
\sum\nolimits_{s=1}^{S}
\left|
\sum\nolimits_{r\in\mathcal B_s}z_{ur}z_{ir}
\right|^2
\right].
\label{eq:musocs}
\end{equation}
Here, $S$ controls the number of modulus-square components and $K$ the rank of the monotonic factor.
Our main configuration sets $S=K=1$, yielding
\begin{equation}
q_{\mu\text{SQ}}(u,i)
=
e^{g_u+h_i}
\left|
\sum\nolimits_{r=1}^{d}z_{ur}z_{ir}
\right|^2,
\label{eq:mu}
\end{equation}
which we denote $\mu$SQ. The main experiments compare SQ and $\mu$SQ, while additional experiments vary $S$ and $K$ to study the effect of circuit structure.
Both interactions yield a nonnegative mass, which we normalise below to obtain the distributions used for learning and recommendation.

\paragraph{Learning the interaction distribution}
We use joint maximum likelihood as the main formulation of \method{}. Normalising $q_\theta$ over all user--item pairs defines
\begin{equation}
p_\theta(u,i)
=
\frac{q_\theta(u,i)}{Z_\theta},
\qquad
Z_\theta
=
\sum_{u\in\mathcal U}
\sum_{i\in\items}
q_\theta(u,i).
\label{eq:joint_distribution}
\end{equation}
For $N=|\train|$ observed interactions, the average negative log-likelihood is
\begin{equation}
\mathcal L_{\mathrm{NLL}}(\theta)
=
-\frac{1}{N}
\sum\nolimits_{(u,i)\in\train}
\log q_\theta(u,i)
+
\log Z_\theta.
\label{eq:joint_nll}
\end{equation}
The first term increases the mass assigned to observed interactions, whereas the partition function accounts for mass over the complete user--item support. During minibatch training, observed interactions are sampled from $\train$, while $Z_\theta$ is evaluated exactly using the contractions derived below. The principal recommendation objective therefore does not require sampled negative items.
At recommendation time the user is observed, so conditioning the joint model gives
\begin{equation}
p_\theta(i\mid u)
=
\frac{q_\theta(u,i)}{Z_\theta(u)},
\qquad
Z_\theta(u)
=
\sum_{i\in\items}
q_\theta(u,i).
\label{eq:conditional}
\end{equation}
For a fixed user, $Z_\theta(u)$ is constant across candidate items; ranking by $p_\theta(i\mid u)$ is therefore equivalent to ranking by $q_\theta(u,i)$.
We also consider conditional maximum likelihood, which directly fits the item distribution given each user. If $n_u$ denotes the number of training interactions involving user $u$,
\begin{equation}
\mathcal L_{\mathrm{CNLL}}(\theta)
=
-\frac{1}{N}
\sum\nolimits_{(u,i)\in\train}
\log q_\theta(u,i)
+
\sum\nolimits_{u\in\mathcal U}
\frac{n_u}{N}\log Z_\theta(u).
\label{eq:nll}
\end{equation}
The distinction from joint training is precisely the user marginal. Since
$p_\theta(u)=Z_\theta(u)/Z_\theta$,
\begin{equation}
\mathcal L_{\mathrm{NLL}}(\theta)
=
\mathcal L_{\mathrm{CNLL}}(\theta)
-
\sum\nolimits_{u\in\mathcal U}
\frac{n_u}{N}\log p_\theta(u).
\label{eq:loss_decomposition}
\end{equation}
Joint maximum likelihood therefore additionally fits the empirical user-frequency distribution. Because these frequencies can reflect exposure and data-collection processes as well as preference~\citep{DBLP:conf/icml/SchnabelSSCJ16}, we assess empirically whether modelling this marginal affects recommendation performance.
The complete training criterion is
\begin{equation}
\mathcal L(\theta)
=
\mathcal L_{\mathrm{NLL}}(\theta)
+
\lambda\Omega(\theta)
+
\mathcal L_{\mathrm{aux}}(\theta),
\label{eq:training_objective}
\end{equation}
with $\mathcal L_{\mathrm{NLL}}$ replaced by $\mathcal L_{\mathrm{CNLL}}$ in the conditional experiments. Encoder-specific auxiliary objectives are retained when present and may themselves use contrasting examples.

\paragraph{Exact normalisation through Gram matrices}
\label{sec:normalization}
The likelihoods above require summing the interaction mass over all items, or over all user--item pairs in the joint case.
For the squared interactions used by \method{}, these sums can be arranged into compact Gram-matrix contractions, specialising standard circuit marginalisation operations to the user--item setting~\citep{DBLP:conf/nips/LoconteMPV23,DBLP:conf/nips/VergariCLTB21}.
For SQ, define
\(
H_U
=
\sum_{u\in\mathcal U}
\widetilde z_u\widetilde z_u^\top,
H_I
=
\sum_{i\in\items}
\widetilde z_i\widetilde z_i^\top.
\label{eq:real_gram}
\)
Using
$q_{\sq}(u,i)=(\widetilde z_u^\top\widetilde z_i)^2$,
the joint and conditional normalisers are
\begin{equation}
Z_\sq=\sum\nolimits_{r,t=1}^{2d}(H_U)_{rt}(H_I)_{rt},
\qquad
Z_\sq(u)=\widetilde z_u^\top H_I\widetilde z_u.
\label{eq:realgram}
\end{equation}
The joint normaliser therefore contracts summaries over all users and items, while the conditional normaliser reuses the same item Gram across users.
For $\mu$SQ, the monotonic factors are absorbed into weighted complex Gram matrices,
\(
G_U
=
\sum\nolimits_{u\in\mathcal U}
e^{g_u}z_u\overline{z_u}^{\top},
G_I
=
\sum_{i\in\items}
e^{h_i}z_i\overline{z_i}^{\top}.
\label{eq:complex_gram}
\)
The corresponding normalisers are
\begin{equation}
Z_\mu=\sum_{r,t=1}^{d}(G_U)_{rt}(G_I)_{rt},
\qquad
Z_\mu(u)=e^{g_u}z_u^\top G_I\overline{z_u}.
\label{eq:complexgram}
\end{equation}

These expressions are exactly the sums of the nonnegative $\mu$SQ masses over the catalogue.

\section{Experimental Setup}
\label{sec:experiments}

This section presents the experimental setup and the results of the circuitised recommender systems. In particular, we aim to answer to the following Research Questions (RQs):

\begin{enumerate}[leftmargin=1cm]
\item[\textbf{RQ1:}] \textit{Can factorisation-based recommenders be circuitised into tractable probabilistic models while retaining or improving recommendation effectiveness?}

\item[\textbf{RQ2:}] \textit{How do joint and conditional maximum-likelihood training differ in ranking performance and probabilistic modelling?}

\item[\textbf{RQ3:}] \textit{What drives the ranking changes of \method: maximum-likelihood training, the circuit interaction, or their combination?}

\item[\textbf{RQ4:}] \textit{How does circuit structure affect ranking, held-out likelihood, and computational cost?}
\end{enumerate}

\paragraph{Datasets}

We evaluate on five datasets spanning different recommendation domains. Following prior multimodal recommendation studies~\citep{DBLP:conf/mm/Zhang00WWW21,DBLP:conf/aaai/Yu0LB25}, we consider three categories from Amazon Reviews~\citep{DBLP:conf/sigir/McAuleyTSH15}: \textit{Baby}, \textit{Sports and Outdoors (Sports)}, and \textit{Clothing, Shoes, and Jewelry (Clothing)}. To assess generalisation beyond the Amazon domains, we additionally include DBbook and MovieLens-1M (ML-1M)~\citep{DBLP:conf/recsys/SpilloMMGLS25}. Dataset statistics and relevance thresholds are reported in \cref{app:metrics}.

\paragraph{Models}

We consider nine recommender architectures spanning classical factorisation, graph-based collaborative filtering, self-supervised learning, and multimodal recommendation. BPRMF~\citep{DBLP:conf/uai/RendleFGS09} serves as the latent-factor baseline; NGCF~\citep{DBLP:conf/sigir/Wang0WFC19} and LightGCN~\citep{DBLP:conf/sigir/0001DWLZ020} represent graph-based collaborative filtering; and SGL~\citep{DBLP:conf/sigir/WuWF0CLX21} augments graph recommendation with self-supervised learning. For multimodal recommendation, we include VBPR~\citep{DBLP:conf/aaai/HeM16}, BM3~\citep{DBLP:conf/www/ZhouZLZMWYJ23}, FREEDOM~\citep{DBLP:conf/mm/ZhouS23}, PGL~\citep{DBLP:conf/aaai/Yu0LB25}, and SLMRec~\citep{DBLP:journals/tmm/TaoLXWYHC23}. Each encoder is evaluated in its original form and with the SQ and $\mu$SQ circuit interactions introduced in \cref{sec:heads}.

\paragraph{Metrics and implementation}

We report Recall and nDCG at a cutoff of 20, ranking over the full eligible catalogue rather than a sampled candidate set; items observed during training are excluded at evaluation time.
For each model, we evaluate the same 30-point hyperparameter grid over learning rate, embedding dimension, and regularisation strength. Models are trained for up to 200 epochs with batch size 1024, and both the hyperparameter configuration and checkpoint are selected by validation Recall@20.
Visual and textual features are obtained with ResNet-50~\citep{DBLP:conf/cvpr/HeZRS16} and MPNet~\citep{DBLP:conf/nips/Song0QLL20}, respectively, following established multimodal recommendation practice~\citep{DBLP:journals/eswa/AttimonelliDFMPN26} and using Ducho~\citep{DBLP:conf/www/AttimonelliDMPG24}. Original and circuitised recommenders are implemented within Elliot~\citep{DBLP:conf/sigir/AnelliBFMMPDN21} using PyTorch. Experiments are run on a single compute node equipped with a NVIDIA A100 GPU.
Complete hyperparameter configurations and additional implementation details are provided in \cref{app:metrics}.

\section{Results}
\label{sec:results}

\begin{table*}[t!]
\centering\scriptsize
\setlength{\tabcolsep}{6pt}
\renewcommand{\arraystretch}{1.15}
\caption{Ranking performance in Recall@20 (R@20) and nDCG@20 (N@20) for the original recommenders (--), SQ, and $\mu$SQ across nine encoders and five datasets. Best results within each encoder--dataset pair are shown in \textbf{bold} and second-best results are \underline{underlined}; $^{\star}$ denotes statistical significant improvements of best circuit over base recommender ($p < 0.05$).
}
\label{tab:joint-anchor}
\begin{tabular}{@{}ll*{5}{cc}@{}}
\toprule
& & \multicolumn{2}{c}{Clothing} & \multicolumn{2}{c}{DBbook} & \multicolumn{2}{c}{Sports} & \multicolumn{2}{c}{Baby} & \multicolumn{2}{c}{ML-1M} \\
\cmidrule(lr){3-4}\cmidrule(lr){5-6}\cmidrule(lr){7-8}\cmidrule(lr){9-10}\cmidrule(l){11-12}
Encoder & Model & R@20 & N@20 & R@20 & N@20 & R@20 & N@20 & R@20 & N@20 & R@20 & N@20 \\
\midrule
\multirow{3}{*}{BPRMF} & -- & 0.0620 & 0.0281 & \underline{0.2637} & \underline{0.1476} & \textbf{0.1004} & \underline{0.0462} & \underline{0.0856} & \underline{0.0383} & 0.2997 & \underline{0.2393} \\
 & SQ & \underline{0.0649} & \underline{0.0304} & 0.2579 & 0.1463 & 0.0934 & 0.0448 & 0.0740 & 0.0342 & \underline{0.3019} & \textbf{0.2403} \\
 & $\mu$SQ & \textbf{0.0682}\rlap{$^\star$} & \textbf{0.0320}\rlap{$^\star$} & \textbf{0.2668}\rlap{$^\star$} & \textbf{0.1522}\rlap{$^\star$} & \underline{0.0995} & \textbf{0.0478} & \textbf{0.0865}\rlap{$^\star$} & \textbf{0.0395}\rlap{$^\star$} & \textbf{0.3044} & 0.2368 \\
\midrule
\multirow{3}{*}{LightGCN} & -- & 0.0629 & 0.0282 & 0.2622 & 0.1403 & 0.0943 & 0.0437 & \textbf{0.0980} & \underline{0.0428} & 0.2890 & 0.2304 \\
 & SQ & \underline{0.0678} & \underline{0.0314} & \textbf{0.2695}\rlap{$^\star$} & \textbf{0.1460}\rlap{$^\star$} & \underline{0.1076} & \underline{0.0495} & \underline{0.0967} & \textbf{0.0436}\rlap{$^\star$} & \underline{0.2980} & \textbf{0.2360}\rlap{$^\star$} \\
 & $\mu$SQ & \textbf{0.0691}\rlap{$^\star$} & \textbf{0.0323}\rlap{$^\star$} & \underline{0.2625} & \underline{0.1408} & \textbf{0.1078}\rlap{$^\star$} & \textbf{0.0514}\rlap{$^\star$} & 0.0956 & 0.0427 & \textbf{0.3025}\rlap{$^\star$} & \underline{0.2357} \\
\midrule
\multirow{3}{*}{NGCF} & -- & 0.0543 & 0.0246 & 0.2562 & 0.1396 & \underline{0.0924} & \underline{0.0423} & 0.0754 & 0.0332 & 0.3013 & 0.2378 \\
 & SQ & \underline{0.0593} & \underline{0.0292} & \underline{0.2591} & \underline{0.1458} & 0.0911 & 0.0420 & \underline{0.0781} & \underline{0.0335} & \underline{0.3027} & \underline{0.2379} \\
 & $\mu$SQ & \textbf{0.0675}\rlap{$^\star$} & \textbf{0.0317}\rlap{$^\star$} & \textbf{0.2672}\rlap{$^\star$} & \textbf{0.1499}\rlap{$^\star$} & \textbf{0.0994}\rlap{$^\star$} & \textbf{0.0478}\rlap{$^\star$} & \textbf{0.0810}\rlap{$^\star$} & \textbf{0.0384}\rlap{$^\star$} & \textbf{0.3047} & \textbf{0.2385} \\
\midrule
\multirow{3}{*}{VBPR} & -- & 0.0705 & 0.0320 & \underline{0.2686} & 0.1507 & 0.1066 & 0.0493 & 0.0944 & 0.0425 & \textbf{0.3014} & \textbf{0.2402} \\
 & SQ & \underline{0.0998} & \underline{0.0466} & \textbf{0.2696}\rlap{$^\star$} & \textbf{0.1601}\rlap{$^\star$} & \textbf{0.1168}\rlap{$^\star$} & \underline{0.0542} & \underline{0.0972} & \textbf{0.0434}\rlap{$^\star$} & 0.2881 & 0.2255 \\
 & $\mu$SQ & \textbf{0.1015}\rlap{$^\star$} & \textbf{0.0471}\rlap{$^\star$} & 0.2684 & \underline{0.1590} & \underline{0.1161} & \textbf{0.0553}\rlap{$^\star$} & \textbf{0.0975}\rlap{$^\star$} & \underline{0.0433} & \underline{0.2942} & \underline{0.2325} \\
\midrule
\multirow{3}{*}{BM3} & -- & \textbf{0.0711}\rlap{$^\star$} & \textbf{0.0326}\rlap{$^\star$} & \textbf{0.2586} & \textbf{0.1407}\rlap{$^\star$} & \underline{0.0985} & 0.0453 & \textbf{0.0960} & \textbf{0.0432} & 0.1748 & 0.1467\\
 & SQ & 0.0675 & 0.0316 & 0.2292 & 0.1296 & 0.0961 & \underline{0.0463} & 0.0803 & \underline{0.0352} & \underline{0.2912} & \underline{0.2316} \\
 & $\mu$SQ & \underline{0.0678} & \underline{0.0318} & \underline{0.2459} & \underline{0.1312} & \textbf{0.0991} & \textbf{0.0480}\rlap{$^\star$} & \underline{0.0823} & \underline{0.0352} & \textbf{0.2956}\rlap{$^\star$} & \textbf{0.2337}\rlap{$^\star$} \\
\midrule
\multirow{3}{*}{FREEDOM} & -- & 0.1019 & 0.0463 & \textbf{0.2926} & \textbf{0.1649} & 0.1161 & 0.0519 & 0.1049 & 0.0463 & 0.2717 & 0.2154 \\
 & SQ & \textbf{0.1073}\rlap{$^\star$} & \textbf{0.0493}\rlap{$^\star$} & 0.2825 & \underline{0.1586} & \underline{0.1232} & \underline{0.0567} & \underline{0.1075} & \underline{0.0474} & \underline{0.2981} & \underline{0.2409} \\
 & $\mu$SQ & \underline{0.1049} & \underline{0.0481} & \underline{0.2881} & 0.1567 & \textbf{0.1250}\rlap{$^\star$} & \textbf{0.0571}\rlap{$^\star$} & \textbf{0.1105}\rlap{$^\star$} & \textbf{0.0482}\rlap{$^\star$} & \textbf{0.2992}\rlap{$^\star$} & \textbf{0.2439}\rlap{$^\star$} \\
\midrule
\multirow{3}{*}{PGL} & -- & 0.0913 & 0.0410 & \textbf{0.2795} & 0.1476 & 0.1142 & 0.0517 & \underline{0.1046} & 0.0461 & 0.2934 & 0.2436 \\
 & SQ & \textbf{0.1050}\rlap{$^\star$} & \textbf{0.0487}\rlap{$^\star$} & 0.2646 & \textbf{0.1622}\rlap{$^\star$} & \textbf{0.1238}\rlap{$^\star$} & \textbf{0.0569}\rlap{$^\star$} & 0.1016 & \underline{0.0462} & \textbf{0.3045}\rlap{$^\star$} & \textbf{0.2479}\rlap{$^\star$} \\
 & $\mu$SQ & \underline{0.0997} & \underline{0.0456} & \underline{0.2723} & \underline{0.1540} & \underline{0.1206} & \underline{0.0551} & \textbf{0.1100}\rlap{$^\star$} & \textbf{0.0481}\rlap{$^\star$} & \underline{0.3043} & \underline{0.2449} \\
\midrule
\multirow{3}{*}{SLMRec} & -- & 0.0700 & 0.0320 & 0.2233 & 0.1318 & \underline{0.0965} & \underline{0.0458} & 0.0742 & \underline{0.0345} & 0.1844 & 0.1285 \\
 & SQ & \underline{0.0729} & \textbf{0.0341}\rlap{$^\star$} & \textbf{0.2365}\rlap{$^\star$} & \textbf{0.1333}\rlap{$^\star$} & 0.0955 & 0.0423 & \underline{0.0914} & \textbf{0.0387}\rlap{$^\star$} & \textbf{0.2924}\rlap{$^\star$} & \textbf{0.2320}\rlap{$^\star$} \\
 & $\mu$SQ & \textbf{0.0732}\rlap{$^\star$} & \underline{0.0336} & \underline{0.2273} & \underline{0.1322} & \textbf{0.1017}\rlap{$^\star$} & \textbf{0.0463}\rlap{$^\star$} & \textbf{0.0916}\rlap{$^\star$} & \textbf{0.0387}\rlap{$^\star$} & \underline{0.2896} & \underline{0.2284} \\
\midrule
\multirow{3}{*}{SGL} & -- & 0.0652 & 0.0303 & 0.2652 & 0.1546 & \underline{0.1066} & \underline{0.0509} & 0.0770 & 0.0373 & 0.2810 & 0.2201 \\
 & SQ & \underline{0.0675} & \underline{0.0315} & \textbf{0.2730}\rlap{$^\star$} & \textbf{0.1589}\rlap{$^\star$} & \textbf{0.1074} & \textbf{0.0519} & \underline{0.0849} & \textbf{0.0411}\rlap{$^\star$} & \textbf{0.2970}\rlap{$^\star$} & \textbf{0.2442}\rlap{$^\star$} \\
 & $\mu$SQ & \textbf{0.0701}\rlap{$^\star$} & \textbf{0.0327}\rlap{$^\star$} & \underline{0.2714} & \underline{0.1565} & 0.1051 & 0.0489 & \textbf{0.0852}\rlap{$^\star$} & \underline{0.0403} & \underline{0.2954} & \underline{0.2429} \\
\bottomrule
\end{tabular}
\end{table*}

\subsection{Circuitisation preserves or improves recommendation effectiveness}
\label{sec:joint_portfolio}

\cref{tab:joint-anchor} compares each original recommender with its SQ and $\mu$SQ counterparts trained by joint maximum likelihood. A circuitised variant attains the highest Recall@20 in 37 of 45 encoder--dataset pairs: $\mu$SQ is best in 25 cases and SQ in 12, while the original recommender is best in 8. For each encoder--dataset pair, statistical significance is assessed between the best-performing circuitised variant and the corresponding original recommender using a paired $t$-test over per-user metric values derived from the recommendation lists~\citep{DBLP:journals/tors/MalitestaCPMNS25}. Significant improvements are marked with $^{\star}$ ($p<0.05$). Thus, circuitisation generally preserves and often improves the ranking effectiveness of the underlying recommender.
The gains are particularly consistent for the simpler factorised and graph-based models. Across BPRMF, LightGCN, NGCF, and VBPR, a circuitised variant achieves the highest Recall@20 in 17 of 20 settings. The effect can be substantial: on Clothing, for example, VBPR improves from $0.0705$ to $0.1015$, while BPRMF, LightGCN, and NGCF also improve under circuitisation. More elaborate architectures show a less uniform pattern: BM3 is the clearest counterexample, whereas FREEDOM, PGL, SLMRec, and SGL benefit on several datasets. The effect of circuitisation therefore depends on the representations supplied by the underlying encoder rather than on one circuit head being uniformly preferable.

Circuitisation also has architecture-dependent computational impact. Across complete epochs, $\mu$SQ is faster on the median dataset for BPRMF, LightGCN, NGCF, and VBPR, but slower for the remaining encoders: for simple models, the removal of negative sampling can outweigh the cost of exact normalisation. For BPRMF, for instance, negative sampling alone costs $8.19$\,ms per batch, whereas the complete circuitised step costs $2.3$\,ms. This advantage disappears when graph propagation or auxiliary objectives dominate computation. Complete timing results are reported in \cref{app:timing}.

We additionally evaluate probability calibration, pairing observed interactions with sampled unobserved items and comparing predicted scores with empirical binary frequencies. Under min--max normalisation, at least one circuitised variant obtains lower calibration error than its matched original recommender in seven of nine encoder--dataset settings. Full results are reported in \cref{app:calibration}.

\emph{These experiments answer \textbf{RQ1}: factorisation-based recommenders can be circuitised into tractable probabilistic models while retaining, and frequently improving, top-$k$ recommendation effectiveness. Gains are most consistent for simple factorised and graph-based encoders, for which circuitisation can also reduce training cost, while supporting probabilistic queries and competitive calibration.}

\subsection{Joint and conditional likelihood yield similar ranking performance}
\label{sec:portfolio}

\begin{figure}[t]
\centering
\setlength{\abovecaptionskip}{0pt}
\resizebox{\textwidth}{!}{\resizebox{\textwidth}{!}{%
\providecommand{\swatch}[2]{{%
\setlength{\fboxsep}{0pt}%
\setlength{\fboxrule}{0.4pt}%
\fcolorbox{#1}{#2}{\rule{0pt}{6pt}\rule{6pt}{0pt}}}}

\begin{tikzpicture}
\begin{groupplot}[
  group style={group size=3 by 1, horizontal sep=1.15cm},
  width=5.2cm,
  height=4.3cm,
  ymin=0,
  ymajorgrids,
  grid style={black!12},
  xtick=data,
  tick label style={font=\scriptsize},
  label style={font=\small},
  title style={font=\small},
  x tick label style={rotate=25, anchor=east},
  enlarge x limits=0.18,
  scaled y ticks=false
]

\nextgroupplot[
  ybar=1.0pt,
  bar width=3.0pt,
  title={Clothing},
  symbolic x coords={BPRMF,LightGCN,NGCF,VBPR},
  ylabel={Recall@20},
  ymax=0.11,
  ytick={0,0.05,0.10},
  yticklabels={0,0.05,0.10},
]
\addplot[fill=blue!35!white, draw=blue!65!black]
coordinates {
  (BPRMF,0.0632)
  (LightGCN,0.0684)
  (NGCF,0.0601)
  (VBPR,0.0996)
};
\addplot[fill=blue!65!black, draw=blue!65!black]
coordinates {
  (BPRMF,0.0649)
  (LightGCN,0.0678)
  (NGCF,0.0593)
  (VBPR,0.0998)
};
\addplot[fill=red!35!white, draw=red!70!black]
coordinates {
  (BPRMF,0.0687)
  (LightGCN,0.0702)
  (NGCF,0.0687)
  (VBPR,0.0985)
};
\addplot[fill=red!70!black, draw=red!70!black]
coordinates {
  (BPRMF,0.0682)
  (LightGCN,0.0691)
  (NGCF,0.0675)
  (VBPR,0.1015)
};

\nextgroupplot[
  ybar=1.0pt,
  bar width=3.0pt,
  title={Sports},
  symbolic x coords={BPRMF,LightGCN,NGCF,VBPR},
  ymax=0.13,
  ytick={0,0.05,0.10},
  yticklabels={0,0.05,0.10},
]
\addplot[fill=blue!35!white, draw=blue!65!black]
coordinates {
  (BPRMF,0.0948)
  (LightGCN,0.1071)
  (NGCF,0.0898)
  (VBPR,0.1150)
};
\addplot[fill=blue!65!black, draw=blue!65!black]
coordinates {
  (BPRMF,0.0934)
  (LightGCN,0.1076)
  (NGCF,0.0911)
  (VBPR,0.1168)
};
\addplot[fill=red!35!white, draw=red!70!black]
coordinates {
  (BPRMF,0.0985)
  (LightGCN,0.1061)
  (NGCF,0.0973)
  (VBPR,0.1176)
};
\addplot[fill=red!70!black, draw=red!70!black]
coordinates {
  (BPRMF,0.0995)
  (LightGCN,0.1078)
  (NGCF,0.0994)
  (VBPR,0.1161)
};

\nextgroupplot[
  ybar=1.0pt,
  bar width=3.0pt,
  title={DBbook},
  symbolic x coords={BPRMF,LightGCN,NGCF,VBPR},
  ymax=0.30,
  ytick={0,0.10,0.20,0.30},
  yticklabels={0,0.10,0.20,0.30},
]
\addplot[fill=blue!35!white, draw=blue!65!black]
coordinates {
  (BPRMF,0.2638)
  (LightGCN,0.2766)
  (NGCF,0.2425)
  (VBPR,0.2736)
};
\addplot[fill=blue!65!black, draw=blue!65!black]
coordinates {
  (BPRMF,0.2579)
  (LightGCN,0.2695)
  (NGCF,0.2591)
  (VBPR,0.2696)
};
\addplot[fill=red!35!white, draw=red!70!black]
coordinates {
  (BPRMF,0.2689)
  (LightGCN,0.2744)
  (NGCF,0.2694)
  (VBPR,0.2694)
};
\addplot[fill=red!70!black, draw=red!70!black]
coordinates {
  (BPRMF,0.2668)
  (LightGCN,0.2625)
  (NGCF,0.2672)
  (VBPR,0.2684)
};

\end{groupplot}

\node[
  anchor=north,
  yshift=-0.75cm,
  font=\small
] at ($(group c1r1.south)!0.5!(group c3r1.south)$) {
  \swatch{blue!65!black}{blue!35!white}~SQ cond.\quad
  \swatch{blue!65!black}{blue!65!black}~SQ joint\quad
  \swatch{red!70!black}{red!35!white}~$\mu$SQ cond.\quad
  \swatch{red!70!black}{red!70!black}~$\mu$SQ joint
};

\end{tikzpicture}
}}
\caption{Recall@20 under conditional and joint maximum likelihood for SQ and $\mu$SQ on representative encoder--dataset pairs. Neither formulation exhibits a systematic advantage.}
\label{fig:joint-vs-cond}
\end{figure}
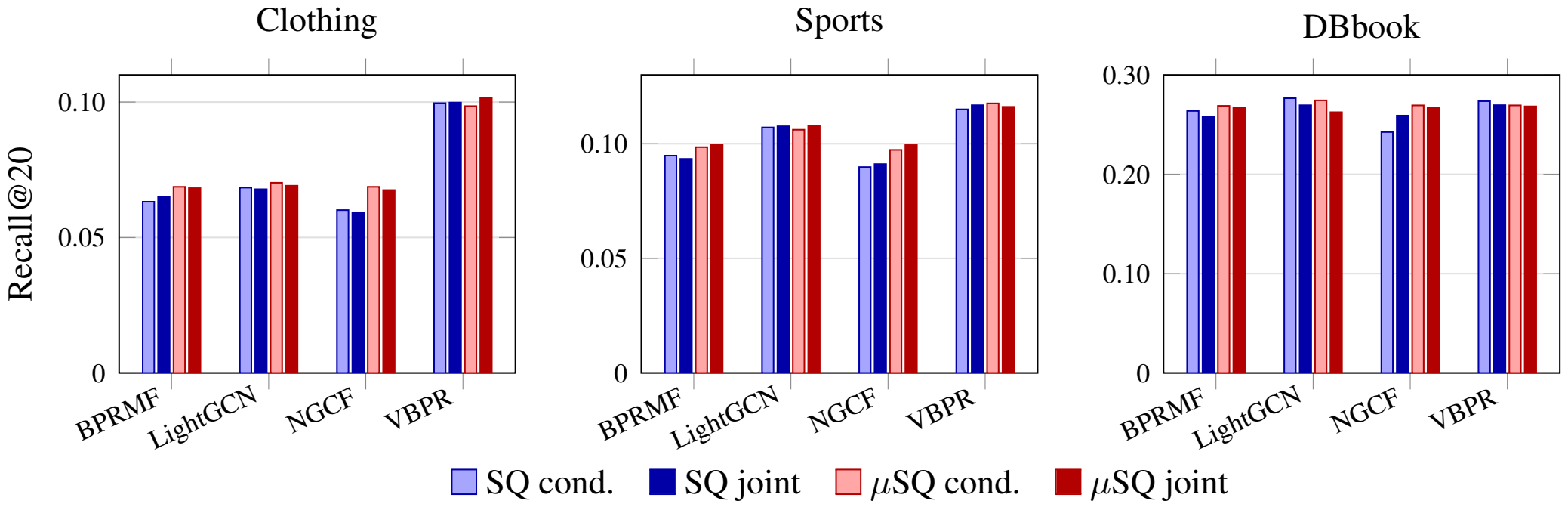

Because recommendation ranks items conditional on a user, we compare joint maximum likelihood in \cref{eq:joint_nll} with conditional maximum likelihood in \cref{eq:nll}, which directly models $p_\theta(i\mid u)$. \Cref{fig:joint-vs-cond} illustrates the comparison on representative settings, while complete conditional results are reported in \cref{app:conditional}. Circuitisation remains competitive under conditional training: a circuitised variant achieves the highest Recall@20 in 34 of 45 encoder--dataset pairs, including 15 of 20 for BPRMF, LightGCN, NGCF, and VBPR. The gains observed in \cref{sec:joint_portfolio} are therefore not specific to joint modelling.

Across the 90 encoder--dataset--head comparisons, joint training yields higher Recall@20 in 48 cases and conditional training in 42, with no significant overall difference (Wilcoxon signed-rank, $p=0.50$). The mean joint-minus-conditional difference is $+0.0007$, and 51 of the 90 absolute differences are below $0.0025$. The split is similarly balanced within each circuit family, with joint training winning 22 of 45 SQ comparisons and 26 of 45 $\mu$SQ comparisons. We therefore find no systematic ranking advantage for either objective.

Their distinction is probabilistic. Since
\(
\log p_\theta(u,i)
=
\log p_\theta(i\mid u)
+
\log p_\theta(u),
\)
joint maximum likelihood additionally models the user marginal $p_\theta(u)$, whereas conditional maximum likelihood fits only $p_\theta(i\mid u)$. For a fixed user, this marginal is constant across candidate items and hence does not directly affect their ordering, although it can influence the shared representations during training. Empirically, this additional modelling does not translate into consistent top-$k$ gains.

\emph{Addressing \textbf{RQ2}, joint and conditional maximum likelihood perform similarly for ranking, while differing in probabilistic scope: conditional training models the item distribution required for recommendation, while joint training additionally provides the user marginal and user--item distribution.}

\subsection{Ranking gains concentrate in the circuitisation recipe}
\label{sec:objectives}

To identify which components of \method{} are associated with the ranking gains, we compare three interactions---Dot, SQ, and $\mu$SQ---under BPR and conditional maximum likelihood for BPRMF, LightGCN, and VBPR on Baby, Clothing, and DBbook.

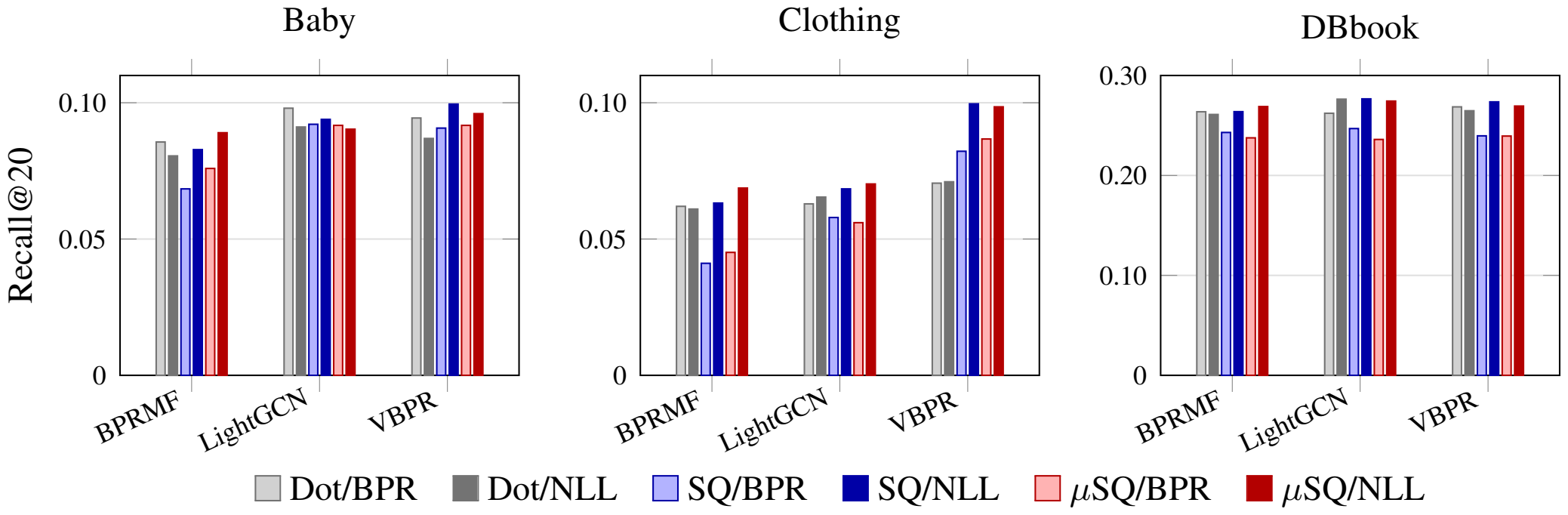
\begin{figure}[t]
\centering
\setlength{\abovecaptionskip}{0pt}
\resizebox{\textwidth}{!}{\resizebox{\textwidth}{!}{%
\providecommand{\swatch}[2]{{%
\setlength{\fboxsep}{0pt}%
\setlength{\fboxrule}{0.4pt}%
\fcolorbox{#1}{#2}{\rule{0pt}{6pt}\rule{6pt}{0pt}}}}

\begin{tikzpicture}
\begin{groupplot}[
  group style={group size=3 by 1, horizontal sep=1.1cm},
  width=5.2cm,
  height=4.3cm,
  ymin=0,
  ymajorgrids,
  grid style={black!12},
  xtick=data,
  tick label style={font=\scriptsize},
  label style={font=\small},
  title style={font=\small},
  x tick label style={rotate=25, anchor=east},
  enlarge x limits=0.28,
  scaled y ticks=false,
]

\nextgroupplot[
  ybar=0.9pt,
  bar width=2.3pt,
  title={Baby},
  symbolic x coords={BPRMF,LightGCN,VBPR},
  ylabel={Recall@20},
  ymax=0.11,
  ytick={0,0.05,0.1},
  yticklabels={0,0.05,0.10},
]
\addplot[fill=black!18, draw=black!55]
coordinates {(BPRMF,0.0856) (LightGCN,0.0980) (VBPR,0.0944)};
\addplot[fill=black!55, draw=black!55]
coordinates {(BPRMF,0.0805) (LightGCN,0.0911) (VBPR,0.0869)};
\addplot[fill=blue!30!white, draw=blue!65!black]
coordinates {(BPRMF,0.0684) (LightGCN,0.0921) (VBPR,0.0907)};
\addplot[fill=blue!65!black, draw=blue!65!black]
coordinates {(BPRMF,0.0828) (LightGCN,0.0939) (VBPR,0.0995)};
\addplot[fill=red!30!white, draw=red!70!black]
coordinates {(BPRMF,0.0759) (LightGCN,0.0917) (VBPR,0.0917)};
\addplot[fill=red!70!black, draw=red!70!black]
coordinates {(BPRMF,0.0890) (LightGCN,0.0903) (VBPR,0.0960)};

\nextgroupplot[
  ybar=0.9pt,
  bar width=2.3pt,
  title={Clothing},
  symbolic x coords={BPRMF,LightGCN,VBPR},
  ymax=0.11,
  ytick={0,0.05,0.1},
  yticklabels={0,0.05,0.10},
]
\addplot[fill=black!18, draw=black!55]
coordinates {(BPRMF,0.0620) (LightGCN,0.0629) (VBPR,0.0705)};
\addplot[fill=black!55, draw=black!55]
coordinates {(BPRMF,0.0610) (LightGCN,0.0654) (VBPR,0.0710)};
\addplot[fill=blue!30!white, draw=blue!65!black]
coordinates {(BPRMF,0.0411) (LightGCN,0.0579) (VBPR,0.0822)};
\addplot[fill=blue!65!black, draw=blue!65!black]
coordinates {(BPRMF,0.0632) (LightGCN,0.0684) (VBPR,0.0996)};
\addplot[fill=red!30!white, draw=red!70!black]
coordinates {(BPRMF,0.0451) (LightGCN,0.0560) (VBPR,0.0867)};
\addplot[fill=red!70!black, draw=red!70!black]
coordinates {(BPRMF,0.0687) (LightGCN,0.0702) (VBPR,0.0985)};

\nextgroupplot[
  ybar=0.9pt,
  bar width=2.3pt,
  title={DBbook},
  symbolic x coords={BPRMF,LightGCN,VBPR},
  ymax=0.30,
  ytick={0,0.1,0.2,0.3},
  yticklabels={0,0.10,0.20,0.30},
]
\addplot[fill=black!18, draw=black!55]
coordinates {(BPRMF,0.2637) (LightGCN,0.2622) (VBPR,0.2686)};
\addplot[fill=black!55, draw=black!55]
coordinates {(BPRMF,0.2610) (LightGCN,0.2763) (VBPR,0.2647)};
\addplot[fill=blue!30!white, draw=blue!65!black]
coordinates {(BPRMF,0.2430) (LightGCN,0.2469) (VBPR,0.2396)};
\addplot[fill=blue!65!black, draw=blue!65!black]
coordinates {(BPRMF,0.2638) (LightGCN,0.2766) (VBPR,0.2736)};
\addplot[fill=red!30!white, draw=red!70!black]
coordinates {(BPRMF,0.2376) (LightGCN,0.2360) (VBPR,0.2394)};
\addplot[fill=red!70!black, draw=red!70!black]
coordinates {(BPRMF,0.2689) (LightGCN,0.2744) (VBPR,0.2694)};

\end{groupplot}

\node[
  anchor=north,
  yshift=-0.78cm,
  font=\small
] at ($(group c1r1.south)!0.5!(group c3r1.south)$) {%
  \swatch{black!55}{black!18}~Dot/BPR\quad
  \swatch{black!55}{black!55}~Dot/NLL\quad
  \swatch{blue!65!black}{blue!30!white}~SQ/BPR\quad
  \swatch{blue!65!black}{blue!65!black}~SQ/NLL\quad
  \swatch{red!70!black}{red!30!white}~$\mu$SQ/BPR\quad
  \swatch{red!70!black}{red!70!black}~$\mu$SQ/NLL
};

\end{tikzpicture}
}}
\caption{Recall@20 across interaction functions and training objectives.}
\label{fig:objectives}
\end{figure}

Dot+BPR corresponds to the original recommender configuration. For Dot+NLL, the conventional dot-product scores are interpreted as logits of a categorical distribution over the complete item catalogue.
The normalisation is evaluated over all items, so Dot+NLL performs exact conditional maximum-likelihood training. SQ+NLL and $\mu$SQ+NLL optimise the same conditional likelihood, but compute the catalogue normaliser through the tractable circuit contractions derived in \cref{sec:method}.
Each interaction--objective configuration is retrained independently using the same hyperparameter search space and selection protocol. \Cref{fig:objectives} summarises the resulting trends, with complete results reported in \cref{app:objectives}.

The effect of the training objective strongly depends on the interaction. Replacing BPR with conditional maximum likelihood improves Recall@20 in only 2 of 9 Dot comparisons, but in all 9 SQ comparisons and 8 of 9 $\mu$SQ comparisons. Conditional likelihood is therefore not consistently beneficial for the conventional dot product: its gains are concentrated in the circuit interactions.

The converse comparison shows the same pattern. Under BPR, replacing Dot with SQ or $\mu$SQ improves only 2 of 18 comparisons. Under conditional likelihood, however, a circuit interaction outperforms Dot+NLL in 17 of 18 comparisons. Consequently, SQ+NLL or $\mu$SQ+NLL achieves the highest Recall@20 in 8 of 9 encoder--dataset settings, with Dot+BPR best only for LightGCN on Baby. The strongest ranking results are therefore associated with the complete circuitisation recipe: combining the circuit interaction with likelihood training.

\emph{Addressing \textbf{RQ3}, neither conditional likelihood nor circuit parametrisation is consistently beneficial. Their combination achieves the best result in eight of nine controlled settings, supporting the effectiveness of the circuitisation recipe.}

\subsection{Additional squared structure benefits likelihood more than ranking}
\label{sec:simplicity}

We examine how the structure of the circuit head affects recommendation and distribution modelling by varying the number of squared components $S$ and the monotonic-factor parameterisation $K$ in \cref{eq:musocs}. Complete results are reported in \cref{app:complexity}.

For $S\in\{1,2,4\}$, we keep the total embedding width fixed at $d=256$, so increasing $S$ repartitions the representation rather than increasing its width. Ranking consistently favours the simpler structure: $S=1$ attains the highest Recall@20 in eight of the nine encoder--dataset settings and outperforms the larger-$S$ alternatives in 16 of 18 pairwise comparisons. The only exception is LightGCN on Baby, where a larger-$S$ configuration performs best. Increasing $S$ therefore provides no systematic benefit for top-$k$ recommendation.

Held-out likelihood shows a different pattern. Relative to $S=1$, additional squared components reduce test NLL in four of six LightGCN comparisons and three of six VBPR comparisons, but in none of the six BPRMF comparisons. The broader $(S,K)$ grid reinforces this distinction: the best-ranking configuration uses $S=1$ in eight of nine encoder--dataset settings, whereas the best-NLL configuration uses $S>1$ in all six LightGCN and VBPR settings. Thus, additional squared structure can improve the fit of the conditional distribution without improving the ordering of its highest-ranked items.

Varying the monotonic factor yields weaker effects. With $S=1$, $K=1$ achieves the highest Recall in seven of nine settings, and increasing $K$ provides no consistent ranking improvement.

\emph{Addressing \textbf{RQ4}, additional circuit structure does not systematically improve ranking. Additional squared structure improves held-out likelihood more consistently, indicating that the structure useful for modelling the full distribution need not coincide with that required for top-$k$ recommendation.}

\section{Related work}

\label{sec:related}

\paragraph{Recommendation objectives and representation learning}

Much of recommender-system research focuses on improving user and item representations through graph propagation, self-supervision, or multimodal information~\citep{DBLP:conf/sigir/Wang0WFC19,DBLP:conf/sigir/0001DWLZ020,DBLP:conf/sigir/WuWF0CLX21,DBLP:conf/aaai/HeM16,DBLP:conf/www/ZhouZLZMWYJ23,DBLP:conf/mm/ZhouS23,DBLP:conf/aaai/Yu0LB25,DBLP:journals/tmm/TaoLXWYHC23}. Many such models nevertheless retain a simple factorised interaction and are trained with BPR, which maximises the likelihood of sampled pairwise preference events~\citep{DBLP:conf/uai/RendleFGS09}. Alternatives to sampled pairwise training include confidence-weighted implicit-feedback factorisation, non-sampling factorisation machines, and multinomial generative recommenders~\citep{DBLP:conf/icdm/HuKV08,DBLP:conf/www/ChenZMLM20,DBLP:conf/www/LiangKHJ18}. \method{} is complementary to these directions: it retains the encoder's representation-learning design and instead turns the final factorised interaction into a tractably normalised probabilistic model, enabling joint or conditional maximum-likelihood training.

\paragraph{From factorisations to probabilistic circuits}
Probabilistic circuits build on a broader line of work on circuits and tractable probabilistic models, where structured sum--product representations enable exact probabilistic inference~\citep{darwiche2003differential,vergari2019tractable,choi2020pc,DBLP:conf/nips/VergariCLTB21}. In parallel, low-rank tensor factorisations provide a classical framework for representing high-dimensional interactions through compact multilinear structure~\citep{DBLP:journals/siamrev/KoldaB09}. Recent work connects these two views by showing that tensor factorisations admit equivalent circuit representations and that signed factorised predictors can be converted into nonnegative, tractably normalisable models through squared constructions~\citep{DBLP:journals/tmlr/LoconteMGPCQVV25,DBLP:conf/nips/LoconteMPV23}. Subsequent work studies more general squared and sum-of-squares circuit families and their representational properties~\citep{DBLP:conf/iclr/LoconteSM0SGV24,DBLP:conf/aaai/LoconteMV25}. We build on these constructions: our contribution is to transfer the factorisation--circuit connection to recommendation, use the circuit as a replaceable interaction head over heterogeneous encoders, and study how maximum-likelihood training and circuit structure affect top-$k$ recommendation and probabilistic modelling.

\section{Conclusion}
\label{sec:conclusion}

We introduced \emph{\method{}}, a recipe for converting factorisation-based recommenders into tractable probabilistic models. \method{} retains the encoder's representation-learning design, replaces the final factorised interaction with a nonnegative circuit head, and enables maximum-likelihood training with exact normalisation. Across nine architectures and five datasets, circuitisation frequently preserves or improves top-$k$ recommendation effectiveness and, for simpler encoders, can also reduce training cost relative to sampled BPR.
Our experiments show that neither likelihood training nor circuits reparametrisation alone is consistently beneficial: instead, the strongest results are obtained when circuit interactions are combined with likelihood training. Joint and conditional maximum likelihood yield similar ranking performance despite differing in probabilistic scope. Additional circuit structure does not systematically improve ranking, although additional squared structure improves held-out likelihood more consistently.
Future work can extend this analysis to other tractable circuit structures and alternative recommendation paradigms, such as sequential recommendation.
Overall, \method{} shows that the shared factorised interaction of existing recommenders can support tractable distribution learning, exact probabilistic queries, and competitive recommendation performance without redesigning their representation-learning machinery.

\clearpage

\subsection*{AI Disclosure Statement}
Generative AI assistants were used only for language polishing. The authors are responsible for all claims, results, and the final manuscript.

\bibliographystyle{iclr2027_conference}
\bibliography{references}
\clearpage
\begin{appendices}

\hypersetup{pdfborder={0 0 0}}

\startcontents[sections]
\printcontents[sections]{l}{1}{\setcounter{tocdepth}{2}}

\hypersetup{pdfborder={0 0 1}}

\clearpage

\section{Datasets and evaluation}
\label[appendix]{app:metrics}

\cref{tab:datasets} summarises the five datasets used in our experiments. The reported user and item counts are computed over the union of identities appearing in the train, validation, and test split files. Ratings at or above the relevance threshold $\tau$ are treated as relevant for ranking evaluation; all recorded training interactions are retained during training.

\begin{table}[h]
\centering\footnotesize
\caption{Dataset statistics. User and item counts cover the union of identities across the train, validation, and test splits. The relevance threshold determines positive labels for ranking evaluation.}
\label{tab:datasets}
\begin{tabular}{@{}lrrrrrr@{}}
\toprule
Dataset & Users & Items & Train & Valid & Test & Threshold\\
\midrule
Clothing & 39,385 & 22,498 & 191,934 & 39,067 & 39,990 & 4\\
DBbook & 6,142 & 5,217 & 44,357 & 9,776 & 9,145 & 1\\
Sports & 35,598 & 18,285 & 217,687 & 37,783 & 39,882 & 4\\
Baby & 19,445 & 7,037 & 118,356 & 20,523 & 21,643 & 4\\
ML-1M & 6,040 & 3,075 & 637,172 & 136,411 & 136,682 & 4\\
\bottomrule
\end{tabular}
\end{table}

Ranking is performed over the full eligible catalogue rather than over sampled candidate sets, avoiding the evaluation distortions that candidate sampling can introduce~\citep{DBLP:conf/kdd/KricheneR20}. We use $\tau=4$ for Baby, Clothing, Sports, and ML-1M, and $\tau=1$ for DBbook. Multimodal models use the retained ResNet-50~\citep{DBLP:conf/cvpr/HeZRS16} visual features and MPNet~\citep{DBLP:conf/nips/Song0QLL20} textual features.

\paragraph{Ranking metrics}
For user $u$, let
\(
T_u=\{i:(u,i,r)\in\test,\ r\geq\tau\},
\qquad
\mathcal U_+=\{u:|T_u|>0\},
\)
and let $L_u=(i_{u1},\ldots,i_{u20})$ denote the top-20 ranked items from the eligible catalogue. We report
\begin{align}
\mathrm{Recall@20}
&=
\frac{1}{|\mathcal U_+|}
\sum_{u\in\mathcal U_+}
\frac{|L_u\cap T_u|}{|T_u|},
\\
\mathrm{nDCG@20}
&=
\frac{1}{|\mathcal U_+|}
\sum_{u\in\mathcal U_+}
\frac{
\sum_{j=1}^{20}G_u(i_{uj})/\log_2(j+1)
}{
\mathrm{IDCG}_u@20
}.
\end{align}

\paragraph{Held-out likelihood.}
We additionally evaluate the conditional likelihood of positive interactions. Let
\(
C_u=[I]\setminus\mathcal I_u^{\mathrm{tr}}
\)
be the recommendation-eligible catalogue for user $u$. We report
\[
-\frac{1}{N}
\sum_{(u,i)\in\mathcal D_{\mathrm{te},+}}
\log
\frac{\nu(u,i)}
     {\sum_{j\in C_u}\nu(u,j)},
\]
where $N$ is the number of finite eligible positive interactions evaluated. The denominator is enumerated exactly over $C_u$ in double precision. This metric averages over held-out interactions, whereas Recall@20 averages over users. It also differs from the training likelihood: training normalises over the full catalogue, while held-out evaluation excludes items already observed in training.

\paragraph{Search and selection}
Each recommender is trained by exploring learning rate in $\{10^{-4},5\cdot10^{-4},10^{-3},5\cdot10^{-3},10^{-2}\}$, embedding dimension in $\{64,256\}$, and regularization in $\{0,10^{-5},10^{-2}\}$. The product is 30 configurations. The search budget is 200 epochs, with batch size 1024 and seed 42. Structural encoder settings are held fixed within a comparison. Validation Recall@20 selects the configuration and epoch, and the selected epoch is replayed for test evaluation.

\clearpage

\section{Conditional-likelihood ranking results}
\label[appendix]{app:conditional}

This appendix reports the full conditional counterpart of \cref{tab:joint-anchor}: the same nine encoders and five datasets, with SQ and $\mu$SQ trained by conditional rather than joint maximum likelihood. \cref{sec:portfolio} summarises the comparison; the two objectives agree
on which encoder families benefit from circuitisation.

\begingroup\catcode96=14
\begin{table*}[t]
\centering
\scriptsize
\setlength{\tabcolsep}{6pt}
\renewcommand{\arraystretch}{1.15}
\caption{\textbf{Conditional training.} Ranking performance in Recall@20 (R@20) and nDCG@20 (N@20) for the original recommenders (--), conditional SQ, and conditional $\mu$SQ across nine encoders and five datasets. Best results within each encoder--dataset pair are shown in \textbf{bold} and second-best results are \underline{underlined}.
}
\label{tab:portfolio}
\begin{tabular}{@{}cl*{5}{cc}@{}}
\toprule
& & \multicolumn{2}{c}{Clothing} & \multicolumn{2}{c}{DBbook} & \multicolumn{2}{c}{Sports} & \multicolumn{2}{c}{Baby} & \multicolumn{2}{c}{ML-1M} \\
\cmidrule(lr){3-4}\cmidrule(lr){5-6}\cmidrule(lr){7-8}\cmidrule(lr){9-10}\cmidrule(l){11-12}
Encoder & Model & R@20 & N@20 & R@20 & N@20 & R@20 & N@20 & R@20 & N@20 & R@20 & N@20 \\
\midrule

\multirow{3}{*}{BPRMF}
& -- & 0.0620 & 0.0281 & 0.2637 & 0.1476 & \textbf{0.1004} & \underline{0.0462} & \underline{0.0856} & \underline{0.0383} & \textbf{0.2997} & \textbf{0.2393} \\
& SQ & \underline{0.0632} & \underline{0.0296} & \underline{0.2638} & \underline{0.1513} & 0.0948 & 0.0445 & 0.0828 & 0.0381 & \underline{0.2977} & 0.2337 \\
& $\mu$SQ & \textbf{0.0687} & \textbf{0.0324} & \textbf{0.2689} & \textbf{0.1531} & \underline{0.0985} & \textbf{0.0479} & \textbf{0.0890} & \textbf{0.0401} & 0.2976 & \underline{0.2339} \\

\addlinespace[2pt]\midrule\addlinespace[2pt]

\multirow{3}{*}{LightGCN}
& -- & 0.0629 & 0.0282 & 0.2622 & 0.1403 & 0.0943 & 0.0437 & \textbf{0.0980} & \textbf{0.0428} & 0.2890 & 0.2304 \\
& SQ & \underline{0.0684} & \underline{0.0320} & \textbf{0.2766} & \textbf{0.1533} & \textbf{0.1071} & \underline{0.0490} & \underline{0.0939} & \underline{0.0421} & \underline{0.2962} & \underline{0.2347} \\
& $\mu$SQ & \textbf{0.0702} & \textbf{0.0328} & \underline{0.2744} & \underline{0.1510} & \underline{0.1061} & \textbf{0.0509} & 0.0903 & \underline{0.0421} & \textbf{0.3013} & \textbf{0.2380} \\

\addlinespace[2pt]\midrule\addlinespace[2pt]

\multirow{3}{*}{NGCF}
& -- & 0.0543 & 0.0246 & \underline{0.2562} & \underline{0.1396} & \underline{0.0924} & 0.0423 & \underline{0.0754} & \underline{0.0332} & \textbf{0.3013} & \textbf{0.2378} \\
& SQ & \underline{0.0601} & \underline{0.0287} & 0.2425 & 0.1319 & 0.0898 & \underline{0.0432} & 0.0747 & 0.0321 & 0.2967 & 0.2335 \\
& $\mu$SQ & \textbf{0.0687} & \textbf{0.0322} & \textbf{0.2694} & \textbf{0.1453} & \textbf{0.0973} & \textbf{0.0475} & \textbf{0.0847} & \textbf{0.0393} & \underline{0.2998} & \underline{0.2349} \\

\addlinespace[2pt]\midrule\addlinespace[2pt]

\multirow{3}{*}{VBPR}
& -- & 0.0705 & 0.0320 & 0.2686 & 0.1507 & 0.1066 & 0.0493 & 0.0944 & 0.0425 & \textbf{0.3014} & \textbf{0.2402} \\
& SQ & \textbf{0.0996} & \textbf{0.0466} & \textbf{0.2736} & \textbf{0.1560} & \underline{0.1150} & \underline{0.0543} & \textbf{0.0995} & \textbf{0.0438} & \underline{0.2949} & \underline{0.2317} \\
& $\mu$SQ & \underline{0.0985} & \underline{0.0457} & \underline{0.2694} & \underline{0.1555} & \textbf{0.1176} & \textbf{0.0556} & \underline{0.0960} & \underline{0.0428} & 0.2909 & 0.2311 \\

\addlinespace[2pt]\midrule\addlinespace[2pt]

\multirow{3}{*}{BM3}
& -- & \textbf{0.0711} & \textbf{0.0326} & \textbf{0.2586} & \textbf{0.1407} & \underline{0.0985} & 0.0453 & \textbf{0.0960} & \textbf{0.0432} & 0.1748 & 0.1467 \\
& SQ & 0.0666 & 0.0314 & \underline{0.2361} & \underline{0.1316} & 0.0970 & \underline{0.0458} & 0.0785 & 0.0346 & \underline{0.2897} & \textbf{0.2335} \\
& $\mu$SQ & \underline{0.0677} & \underline{0.0318} & 0.2323 & 0.1267 & \textbf{0.1002} & \textbf{0.0482} & \underline{0.0851} & \underline{0.0361} & \textbf{0.2910} & \underline{0.2334} \\

\addlinespace[2pt]\midrule\addlinespace[2pt]

\multirow{3}{*}{FREEDOM}
& -- & 0.1019 & 0.0463 & \textbf{0.2926} & \textbf{0.1649} & 0.1161 & 0.0519 & 0.1049 & 0.0463 & 0.2717 & 0.2154 \\
& SQ & \textbf{0.1047} & \textbf{0.0478} & 0.2826 & \underline{0.1614} & \underline{0.1211} & \underline{0.0555} & \underline{0.1078} & \underline{0.0478} & \underline{0.3021} & \underline{0.2440} \\
& $\mu$SQ & \underline{0.1038} & \underline{0.0473} & \underline{0.2864} & 0.1592 & \textbf{0.1247} & \textbf{0.0567} & \textbf{0.1103} & \textbf{0.0486} & \textbf{0.3044} & \textbf{0.2442} \\

\addlinespace[2pt]\midrule\addlinespace[2pt]

\multirow{3}{*}{PGL}
& -- & 0.0913 & 0.0410 & \textbf{0.2795} & 0.1476 & 0.1142 & 0.0517 & \textbf{0.1046} & \underline{0.0461} & 0.2934 & 0.2436 \\
& SQ & \textbf{0.1036} & \textbf{0.0481} & 0.2742 & \textbf{0.1634} & \textbf{0.1252} & \textbf{0.0568} & 0.1009 & 0.0453 & \underline{0.3083} & \textbf{0.2503} \\
& $\mu$SQ & \underline{0.1007} & \underline{0.0462} & \underline{0.2778} & \underline{0.1530} & \underline{0.1214} & \underline{0.0555} & \underline{0.1044} & \textbf{0.0468} & \textbf{0.3097} & \underline{0.2501} \\

\addlinespace[2pt]\midrule\addlinespace[2pt]

\multirow{3}{*}{SLMRec}
& -- & 0.0700 & 0.0320 & 0.2233 & \textbf{0.1318} & 0.0965 & \underline{0.0458} & \underline{0.0742} & \underline{0.0345} & 0.1844 & 0.1285 \\
& SQ & \textbf{0.0722} & \textbf{0.0337} & \underline{0.2246} & 0.1174 & \textbf{0.0992} & \textbf{0.0472} & \textbf{0.0931} & \textbf{0.0401} & \textbf{0.2965} & \textbf{0.2368} \\
& $\mu$SQ & \underline{0.0708} & \underline{0.0331} & \textbf{0.2255} & \underline{0.1278} & \underline{0.0967} & \underline{0.0458} & 0.0546 & 0.0230 & \underline{0.2910} & \underline{0.2338} \\

\addlinespace[2pt]\midrule\addlinespace[2pt]

\multirow{3}{*}{SGL}
& -- & 0.0652 & 0.0303 & 0.2652 & 0.1546 & 0.1066 & \underline{0.0509} & 0.0770 & 0.0373 & 0.2810 & 0.2201 \\
& SQ & \underline{0.0678} & \underline{0.0315} & \textbf{0.2697} & \textbf{0.1590} & \textbf{0.1085} & \textbf{0.0524} & \textbf{0.0853} & \underline{0.0391} & \textbf{0.2884} & \underline{0.2252} \\
& $\mu$SQ & \textbf{0.0698} & \textbf{0.0326} & \underline{0.2685} & \underline{0.1565} & \underline{0.1074} & 0.0505 & \underline{0.0848} & \textbf{0.0400} & \underline{0.2874} & \textbf{0.2266} \\

\bottomrule
\end{tabular}
\end{table*}
\endgroup

\clearpage

\section{Additional ablations}
\label[appendix]{app:results}

\subsection{Score--objective ablation}
\label[appendix]{app:objectives}

This subsection reports the full numbers behind \cref{fig:objectives}: the controlled
score--objective ablation of \cref{sec:objectives}, crossing the three interactions with the
two training objectives on three encoders and three datasets.

\begin{table}[t]
\centering
\footnotesize
\setlength{\tabcolsep}{5pt}
\renewcommand{\arraystretch}{1.12}
\caption{Recall@20 for the controlled score--objective ablation. Best and second-best results within each encoder--dataset pair are shown in \textbf{bold} and \underline{underlined}, respectively.}
\label{tab:objectives}
\begin{tabular}{@{}ll*{3}{cc}@{}}
\toprule
& & \multicolumn{2}{c}{Baby} & \multicolumn{2}{c}{Clothing} & \multicolumn{2}{c}{DBbook} \\
\cmidrule(lr){3-4}\cmidrule(lr){5-6}\cmidrule(l){7-8}
Encoder & Head & BPR & NLL & BPR & NLL & BPR & NLL \\
\midrule

\multirow{3}{*}{BPRMF}
& Dot & \underline{0.0856} & 0.0805 & 0.0620 & 0.0610 & 0.2637 & 0.2610 \\
& SQ & 0.0684 & 0.0828 & 0.0411 & \underline{0.0632} & 0.2430 & \underline{0.2638} \\
& $\mu$SQ & 0.0759 & \textbf{0.0890} & 0.0451 & \textbf{0.0687} & 0.2376 & \textbf{0.2689} \\

\addlinespace[2pt]\midrule\addlinespace[2pt]

\multirow{3}{*}{LightGCN}
& Dot & \textbf{0.0980} & 0.0911 & 0.0629 & 0.0654 & 0.2622 & \underline{0.2763} \\
& SQ & 0.0921 & \underline{0.0939} & 0.0579 & \underline{0.0684} & 0.2469 & \textbf{0.2766} \\
& $\mu$SQ & 0.0917 & 0.0903 & 0.0560 & \textbf{0.0702} & 0.2360 & 0.2744 \\

\addlinespace[2pt]\midrule\addlinespace[2pt]

\multirow{3}{*}{VBPR}
& Dot & 0.0944 & 0.0869 & 0.0705 & 0.0710 & 0.2686 & 0.2647 \\
& SQ & 0.0907 & \textbf{0.0995} & 0.0822 & \textbf{0.0996} & 0.2396 & \textbf{0.2736} \\
& $\mu$SQ & 0.0917 & \underline{0.0960} & 0.0867 & \underline{0.0985} & 0.2394 & \underline{0.2694} \\

\bottomrule
\end{tabular}
\end{table}

\subsection{Circuit structure: monotonic rank and number of squares}
\label[appendix]{app:complexity}

\paragraph{Monotonic rank}
\cref{tab:monotone} varies the rank $K$ of the monotonic factor while keeping $S=1$. Increasing $K$ provides no systematic ranking benefit. The $K=1$ configuration achieves the highest Recall@20 in seven of the nine encoder--dataset pairs; the only exceptions are BPRMF on Clothing, where $K=2$ is marginally higher, and VBPR on Baby, where $K=2$ and $K=4$ tie for the best result. Larger ranks can instead reduce ranking performance, most visibly for LightGCN, for which Recall@20 decreases with $K$ on all three datasets. Thus, within the tested configurations, additional monotonic components are not required for strong top-$k$
performance.

\begin{table}[t]
\centering
\footnotesize
\setlength{\tabcolsep}{4pt}
\renewcommand{\arraystretch}{1.12}
\caption{Recall@20 varying the rank $K$ of the monotonic factor of~\cref{eq:musocs}. Best and second-best results within each encoder--dataset pair are shown in \textbf{bold} and \underline{underlined}, respectively.}
\label{tab:monotone}
\begin{tabular}{@{}llrrr@{}}
\toprule
Encoder & Rank & Baby & Clothing & DBbook \\
\midrule

\multirow{5}{*}{BPRMF}
& $K=1$     & \textbf{0.0890}   & \underline{0.0687} & \textbf{0.2689} \\
& $K=2$     & 0.0886   & \textbf{0.0688} & 0.2682 \\
& $K=4$     & \underline{0.0887}   & \underline{0.0687} & 0.2682 \\
& $K=8$     & 0.0885   & 0.0673 & \underline{0.2685} \\

\addlinespace[2pt]\midrule\addlinespace[2pt]

\multirow{5}{*}{LightGCN}
& $K=1$     & \textbf{0.0903}   & \textbf{0.0702} & \underline{0.2744} \\
& $K=2$     & 0.0858 & 0.0679 & 0.2731 \\
& $K=4$     & 0.0831 & 0.0682 & 0.2663 \\
& $K=8$     & 0.0845 & 0.0658 & 0.2604 \\

\addlinespace[2pt]\midrule\addlinespace[2pt]

\multirow{5}{*}{VBPR}
& $K=1$     & 0.0960 & \underline{0.0985} & \underline{0.2694} \\
& $K=2$     & \textbf{0.0979} & 0.0973 & 0.2689 \\
& $K=4$     & {0.0969} & 0.0974 & 0.2684 \\
& $K=8$     & \underline{0.0973} & 0.0958 & 0.2692 \\

\bottomrule
\end{tabular}
\end{table}

\paragraph{Number of squared components}
\cref{tab:sos} varies $S\in\{1,2,4\}$ while leaving the remaining circuit configuration unchanged.
Ranking strongly favours the simplest structure. $S=1$ attains the highest Recall@20 in eight of the nine encoder--dataset pairs and outperforms the larger-$S$ alternatives in 16 of 18 pairwise comparisons. The only exception is LightGCN on Baby, where $S=2$ and $S=4$ attain the same highest displayed Recall@20. Thus, partitioning the representation into additional squared components provides no systematic benefit for top-$k$ recommendation.

Held-out likelihood exhibits a different pattern. Relative to $S=1$, larger values of $S$ reduce test NLL in four of six LightGCN comparisons and three of six VBPR comparisons, but in none of the six BPRMF comparisons. Additional squared structure can therefore improve the fit of the conditional distribution without improving the ordering of its highest-scoring items.

\begin{table}[t]
\centering\footnotesize
\setlength{\tabcolsep}{5pt}
\renewcommand{\arraystretch}{1.12}
\caption{Effect of the number of squared components $S$ (\cref{eq:musocs}) on NLL and Recall@20. \textbf{Bold} denotes the best NLL and Recall within each encoder--dataset pair.}
\label{tab:sos}
\begin{tabular}{@{}ll*{3}{rr}@{}}
\toprule
& & \multicolumn{2}{c}{Baby}
& \multicolumn{2}{c}{Clothing}
& \multicolumn{2}{c}{DBbook} \\
\cmidrule(lr){3-4}
\cmidrule(lr){5-6}
\cmidrule(l){7-8}
Encoder & $S$
& NLL$\downarrow$ & R@20$\uparrow$
& NLL$\downarrow$ & R@20$\uparrow$
& NLL$\downarrow$ & R@20$\uparrow$ \\
\midrule

\multirow{3}{*}{BPRMF}
& $1$ & \textbf{8.407} & \textbf{0.0890}
      & \textbf{9.734} & \textbf{0.0687}
      & \textbf{6.974} & \textbf{0.2689} \\
& $2$ & 8.519 & 0.0820
      & 11.192 & 0.0605
      & 7.217 & 0.2549 \\
& $4$ & 8.514 & 0.0787
      & 12.325 & 0.0544
      & 7.113 & 0.2512 \\

\addlinespace[2pt]\midrule\addlinespace[2pt]

\multirow{3}{*}{LightGCN}
& $1$ & 8.241 & 0.0903
      & 9.507 & \textbf{0.0702}
      & \textbf{6.811} & \textbf{0.2744} \\
& $2$ & 8.165 & \textbf{0.0916}
      & 9.451 & 0.0687
      & 6.978 & 0.2699 \\
& $4$ & \textbf{8.038} & 0.0916
      & \textbf{9.396} & 0.0680
      & 6.896 & 0.2676 \\

\addlinespace[2pt]\midrule\addlinespace[2pt]

\multirow{3}{*}{VBPR}
& $1$ & 8.183 & \textbf{0.0960}
      & 9.241 & \textbf{0.0985}
      & 6.924 & \textbf{0.2694} \\
& $2$ & 8.262 & 0.0926
      & \textbf{9.209} & 0.0943
      & \textbf{6.896} & 0.2690 \\
& $4$ & \textbf{8.090} & 0.0953
      & 9.911 & 0.0925
      & 6.996 & 0.2593 \\

\bottomrule
\end{tabular}
\end{table}

\paragraph{Joint variation of $S$ and $K$}
\cref{tab:sosfull} jointly varies the two structural choices. The one-dimensional ablations appear as slices of this grid: the $K=1$ column recovers the square-count comparison in \cref{tab:sos}, while the $S=1$ rows recover the monotonic-rank comparison in \cref{tab:monotone}.

These results reinforce the distinction between ranking and likelihood. A configuration with $S=1$ achieves the highest Recall@20 in eight of the nine encoder--dataset blocks; only LightGCN on Baby prefers a larger number of squares. In contrast, the best-NLL configuration uses $S>1$ in all six LightGCN and VBPR blocks, whereas all three BPRMF blocks favour $S=1$. The usefulness of additional squared structure for distribution modelling is therefore encoder-dependent, while its contribution to ranking remains limited.

Overall, these experiments indicate that the circuit structure preferred for modelling the full conditional distribution need not be the one preferred for top-$k$ recommendation. Additional squared components can improve held-out likelihood, particularly for LightGCN and VBPR, while the simplest $S=1$ structure remains sufficient for ranking in most
settings.

\begin{table}[t]
\centering\footnotesize
\setlength{\tabcolsep}{4.2pt}
\renewcommand{\arraystretch}{1.08}
\caption{NLL and Recall@20 over the $S\in\{1,2,4\}$ and $K\in\{1,2,4\}$ circuit-structure grid (see \cref{eq:musocs}). Within each encoder--dataset--$S$ block, \textbf{bold} and \underline{underlined} values denote the best and second-best results, respectively.}
\label{tab:sosfull}

\begin{tabular}{@{}lcc*{3}{rr}@{}}
\toprule
& & &
\multicolumn{2}{c}{Baby} &
\multicolumn{2}{c}{Clothing} &
\multicolumn{2}{c}{DBbook} \\
\cmidrule(lr){4-5}
\cmidrule(lr){6-7}
\cmidrule(l){8-9}
Encoder & $S$ & $K$
& NLL$\downarrow$ & R@20$\uparrow$
& NLL$\downarrow$ & R@20$\uparrow$
& NLL$\downarrow$ & R@20$\uparrow$ \\
\midrule

\multirow{9}{*}{BPRMF}
& \multirow{3}{*}{1}
& 1
& {8.407} & \textbf{0.0890}
& \textbf{9.734} & \underline{0.0687}
& \textbf{6.974} & \textbf{0.2689} \\

& & 2
& \textbf{8.395} & 0.0886
& 9.748 & \textbf{0.0688}
& {6.996} & \underline{0.2682} \\

& & 4
& \underline{8.399} & \underline{0.0887}
& \underline{9.741} & \underline{0.0687}
& \underline{6.989} & \underline{0.2682} \\

\cmidrule(l){2-9}

& \multirow{3}{*}{2}
& 1
& \underline{8.519} & \underline{0.0820}
& \underline{11.192} & \underline{0.0605}
& 7.217 & 0.2549 \\

& & 2
& 8.514 & 0.0815
& 11.216 & \textbf{0.0609}
& \underline{7.081} & \textbf{0.2530} \\

& & 4
& \textbf{8.512} & \textbf{0.0822}
& \textbf{10.655} & 0.0596
& \textbf{7.058} & \underline{0.2538} \\

\cmidrule(l){2-9}

& \multirow{3}{*}{4}
& 1
& 8.514 & 0.0787
& \textbf{12.325} & 0.0544
& \textbf{7.113} & \textbf{0.2512} \\

& & 2
& \underline{8.513} & \textbf{0.0782}
& 12.417 & \underline{0.0548}
& \underline{7.267} & \underline{0.2507} \\

& & 4
& \textbf{8.506} & \underline{0.0785}
& \underline{12.372} & \textbf{0.0550}
& 7.270 & 0.2501 \\

\midrule

\multirow{9}{*}{LightGCN}
& \multirow{3}{*}{1}
& 1
& \textbf{8.241} & \textbf{0.0903}
& \textbf{9.507} & \textbf{0.0702}
& \textbf{6.811} & \textbf{0.2744} \\

& & 2
& \underline{8.296} & \underline{0.0858}
& \underline{9.555} & 0.0679
& \underline{6.894} & \underline{0.2731} \\

& & 4
& 8.343 & 0.0831
& 9.604 & \underline{0.0682}
& 6.959 & 0.2663 \\

\cmidrule(l){2-9}

& \multirow{3}{*}{2}
& 1
& \textbf{8.165} & \textbf{0.0916}
& 9.451 & \textbf{0.0687}
& 6.978 & 0.2699 \\

& & 2
& \underline{8.239} & 0.0868
& 9.477 & \underline{0.0682}
& \textbf{6.792} & 0.2719 \\

& & 4
& 8.458 & \underline{0.0881}
& 9.507 & 0.0668
& \underline{6.856} & 0.2712 \\

\cmidrule(l){2-9}

& \multirow{3}{*}{4}
& 1
& \textbf{8.038} & \textbf{0.0916}
& \textbf{9.396} & \underline{0.0680}
& \underline{6.896} & \textbf{0.2676} \\

& & 2
& \underline{8.136} & \underline{0.0908}
& \underline{9.429} & 0.0670
& 6.984 & 0.2565 \\

& & 4
& 8.436 & 0.0837
& 9.471 & \textbf{0.0682}
& \textbf{6.779} & \underline{0.2651} \\

\midrule

\multirow{9}{*}{VBPR}
& \multirow{3}{*}{1}
& 1
& \underline{8.183} & {0.0960}
& \underline{9.241} & \textbf{0.0985}
& 6.924 & \textbf{0.2694} \\

& & 2
& \textbf{8.027} & \textbf{0.0979}
& \textbf{9.235} & 0.0973
& \underline{6.922} & \underline{0.2689} \\

& & 4
& 8.327 & \underline{0.0969}
& 9.314 & \underline{0.0974}
& \textbf{6.915} & 0.2684 \\

\cmidrule(l){2-9}

& \multirow{3}{*}{2}
& 1
& 8.262 & 0.0926
& \textbf{9.209} & \textbf{0.0943}
& 6.896 & \textbf{0.2690} \\

& & 2
& \textbf{8.154} & \textbf{0.0970}
& \underline{9.588} & \underline{0.0937}
& \textbf{6.865} & 0.2589 \\

& & 4
& \underline{8.258} & \underline{0.0956}
& 9.589 & 0.0935
& \underline{6.874} & \underline{0.2623} \\

\cmidrule(l){2-9}

& \multirow{3}{*}{4}
& 1
& \textbf{8.090} & \underline{0.0953}
& \textbf{9.911} & \textbf{0.0925}
& \underline{6.996} & \textbf{0.2593} \\

& & 2
& \underline{8.113} & 0.0951
& 10.029 & 0.0919
& 7.009 & 0.2545 \\

& & 4
& 8.126 & \textbf{0.0971}
& \underline{10.018} & \underline{0.0920}
& \textbf{6.851} & \underline{0.2582} \\

\bottomrule
\end{tabular}
\end{table}

\clearpage
\section{Time measurements}
\label[appendix]{app:timing}

We compare the wall-clock cost of \method{} with that of each encoder's original training procedure. For every encoder and embedding width, we measure the time required to complete one training epoch for (i) the original recommender with its native objective and (ii) its $\mu$SQ circuitisation trained by maximum likelihood. Both measurements include the complete training loop. We report
\[
\rho
=
\frac{\text{seconds per epoch of }\mu\text{SQ}}
     {\text{seconds per epoch of the original model}},
\]
so $\rho<1$ indicates that the circuitised model is faster. \cref{tab:timing} reports the median ratio across the five datasets together with its range.

\begin{table}[t]
\centering\scriptsize
\caption{Per-epoch wall-clock ratio between $\mu$SQ and the original recommender, reported as median and range across five datasets. Ratios below one favour $\mu$SQ. Bold marks the lower median across widths within each encoder.}
\label{tab:timing}
\begin{tabular}{@{}lrrrr@{}}
\toprule
Encoder & Median/$64$ & Range/$64$ & Median/$256$ & Range/$256$\\
\midrule
BPRMF & 0.63 & [0.47, 0.79] & \textbf{0.58} & [0.50, 0.69]\\
LightGCN & \textbf{0.42} & [0.41, 0.50] & 0.60 & [0.58, 0.67]\\
NGCF & 0.57 & [0.53, 0.62] & \textbf{0.52} & [0.40, 0.64]\\
VBPR & \textbf{0.56} & [0.52, 0.64] & 0.68 & [0.49, 0.76]\\
BM3 & \textbf{2.05} & [1.97, 2.13] & 2.78 & [2.12, 3.35]\\
FREEDOM & 1.75 & [1.60, 2.12] & \textbf{1.57} & [1.47, 1.80]\\
PGL & \textbf{1.19} & [1.07, 1.46] & 1.26 & [1.12, 1.57]\\
SLMRec & \textbf{1.43} & [1.21, 1.61] & 2.73 & [1.14, 2.92]\\
SGL & \textbf{2.18} & [2.03, 2.36] & 2.91 & [2.38, 3.46]\\
\bottomrule
\end{tabular}
\end{table}

The aggregate measurements reveal a clear dependence on the underlying encoder. For BPRMF, LightGCN, NGCF, and VBPR, $\mu$SQ is faster than the original training procedure across the median dataset. In contrast, BM3, FREEDOM, PGL, SLMRec, and especially SGL incur additional cost. To understand this difference, we separately profile the main components of a training step at $d=64$.

\paragraph{Negative sampling can dominate simple anchors}
Sampling 1024 negative items takes $8.1$--$9.9$\,ms across the five datasets and two embedding widths (median $8.2$\,ms, $n=80$).
Its cost varies little with catalogue size: the median is $8.2$\,ms on DBbook and $8.6$\,ms on Clothing, despite the latter having more than four times as many items.
This overhead is substantial for lightweight recommenders. For BPRMF, for example, the complete profiled $\mu$SQ step takes $2.3$\,ms, less than one third of the negative-sampling cost alone. Removing sampled pairwise training can therefore more than compensate for the cost of exact normalisation in such models.

\paragraph{Gram computation is comparatively small}
The additional operation specific to maximum-likelihood training with $\mu$SQ is the construction and contraction of Gram matrices. Across the profiled models, this contribution is approximately $1.1$--$2.4$\,ms per batch. Its cost is determined by catalogue size, embedding width, and the required contractions rather than by the recommender architecture itself. Individual Gram construction is highly efficient on the GPU: at $d=256$, for example, one Gram takes $0.687$\,ms on DBbook ($I=5{,}217$) and $0.684$\,ms on Clothing ($I=22{,}498$). Thus, in the lightweight models, the cost introduced by exact normalisation is smaller than the sampling overhead it replaces.

\paragraph{Encoder and auxiliary costs govern the computational trade-off}

Several recommenders optimise auxiliary terms in addition to the principal recommendation objective. In the original implementations, sampled negatives can often be shared across these terms, whereas the corresponding circuitised objectives may require additional normalisation computations. FREEDOM, for example, evaluates three normalisers where its original training procedure samples negatives once. Consequently, when auxiliary computation already accounts for a large fraction of the training step---approximately $45\%$ for BM3, $57\%$ for FREEDOM, and $96.5\%$ for SGL--
the saving from removing negative sampling is insufficient to offset the additional circuit computation.

These measurements explain why the computational effect of circuitisation is architecture-dependent. It can reduce training cost when negative sampling represents a substantial fraction of an otherwise inexpensive training step, while propagation-heavy encoders and auxiliary-objective-heavy models can incur a net overhead.

\clearpage

\begin{figure}[t]
\centering
\resizebox{\textwidth}{!}{\input{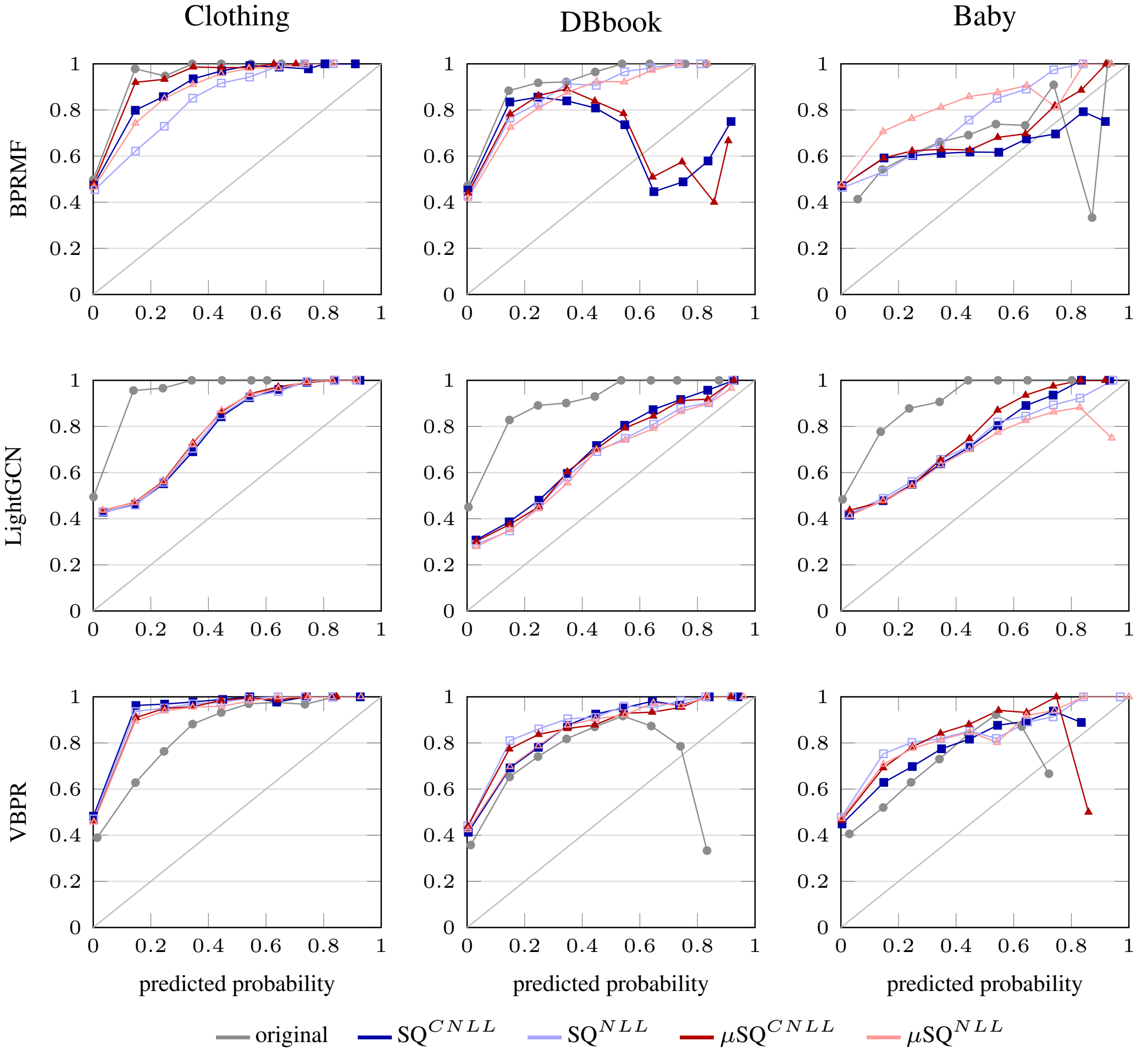}}
\caption{Calibration diagrams of circuits versus base recommendation models: ratio of positives against predicted probability, one panel per encoder and dataset, one line per variant, with the occupied-bin ECE beside each label. Curves closer to the diagonal are better calibrated.}

\label{fig:calibration-minmax}
\end{figure}

\section{Calibration}
\label[appendix]{app:calibration}

Exact normalisation makes $p_\theta(i\mid u)$ a well-defined categorical distribution, but does not imply by itself that the model's scores are calibrated as binary indicators of observed interactions.
Thus, we evaluate a separate binary calibration diagnostic\citet{DBLP:conf/nips/LoconteMPV23}, whose reliability curves are shown in \cref{fig:calibration-minmax}.
Each held-out positive interaction is paired with one sampled unobserved item, yielding a balanced binary prediction task. Negatives exclude items already observed by the user and relevant test positives. Original recommenders contribute their raw scores, while SQ and $\mu$SQ contribute their log masses, $s(u,i)=\log q_\theta(u,i)$. These scores are mapped to $[0,1]$ using min--max normalisation. Accordingly, this experiment evaluates calibration under the sampled binary interaction task.

Because these quantities are defined on different scales, we map them to
$[0,1]$ using training-set min--max normalisation,
\begin{equation}
\widehat c_{\mathrm{mm}}(u,i)
=
\operatorname{clip}_{[0,1]}
\left(
\frac{s(u,i)-s_{\min}^{\mathrm{train}}}
{s_{\max}^{\mathrm{train}}-s_{\min}^{\mathrm{train}}}
\right).
\label{eq:calibration_transform}
\end{equation}
This provides a common bounded scale without imposing a model-specific link
function. Predictions are assigned to ten uniform-width bins and we compute the mean absolute deviation between
the mean transformed score and empirical positive frequency over occupied
bins:
\begin{equation}
\mathrm{ECE}_{\mathrm{occ}}
=
\frac{1}{|\mathcal B_+|}
\sum_{b\in\mathcal B_+}
\left|
\frac{1}{|B_b|}\sum_{j\in B_b}\widehat c_j
-
\frac{1}{|B_b|}\sum_{j\in B_b}Y_j
\right|,
\label{eq:calibration_ece}
\end{equation}
where $\mathcal B_+$ denotes the set of nonempty bins. Unlike conventional
sample-weighted ECE, each occupied bin contributes equally.

\begin{table}[t]
\centering
\footnotesize
\setlength{\tabcolsep}{7pt}
\renewcommand{\arraystretch}{1.12}
\caption{Min--max score-based calibration diagnostic. Values are
$\mathrm{ECE}_{\mathrm{occ}}$ over ten uniform-width bins; lower is better.
\textbf{Bold} denotes the lowest value within each encoder--dataset block.}
\label{tab:calibration}
\begin{tabular}{@{}llrrr@{}}
\toprule
Encoder & Variant & Baby & Clothing & DBbook \\
\midrule

\multirow{3}{*}{BPRMF}
& Original & 0.2759 & 0.4988 & 0.4684 \\
& SQ       & \textbf{0.2062} & \textbf{0.4155} & \textbf{0.3679} \\
& $\mu$SQ  & 0.2144 & 0.5286 & 0.3872 \\

\addlinespace[2pt]\midrule\addlinespace[2pt]

\multirow{3}{*}{LightGCN}
& Original & 0.4857 & 0.5846 & 0.4486 \\
& SQ       & \textbf{0.2513} & \textbf{0.2943} & 0.2118 \\
& $\mu$SQ  & 0.2752 & 0.3080 & \textbf{0.1978} \\

\addlinespace[2pt]\midrule\addlinespace[2pt]

\multirow{3}{*}{VBPR}
& Original & \textbf{0.3251} & \textbf{0.3629} & 0.3774 \\
& SQ       & 0.3342 & 0.4485 & \textbf{0.3680} \\
& $\mu$SQ  & 0.4186 & 0.4771 & 0.3741 \\

\bottomrule
\end{tabular}
\end{table}

At least one circuit variant achieves lower ECE than its matched original recommender in seven of the nine encoder--dataset pairs. The two exceptions are VBPR on Baby and Clothing. Among the circuit heads, SQ obtains lower ECE than $\mu$SQ in eight of nine matched comparisons, with LightGCN on DBbook as the only exception. This ordering differs from the ranking results, where $\mu$SQ is often competitive with or stronger than SQ, indicating that top-$k$ effectiveness and this score-based diagnostic capture different properties of the learned interactions.

\end{appendices}

\end{document}